\documentclass[aps,10pt,pre,floatfix,twocolumn,superscriptaddress]{revtex4-2}

\usepackage{color}
\usepackage[multidot]{grffile}
\usepackage{graphicx}
\usepackage{amsmath, amsthm, amssymb}
\usepackage{csquotes}
\graphicspath{{./Figures/}}

\newcommand{\be}{\begin{equation}}
\newcommand{\ee}{\end{equation}}
\newcommand{\bea}{\begin{eqnarray}}
\newcommand{\eea}{\end{eqnarray}}

\begin{document}

\title{Shocks in Continuously Driven Compressible Gases: Core Scaling and Universality}

\author{Amit Kumar}
\email{amit.k@icts.res.in}
\affiliation{International Centre for Theoretical Sciences, Tata Institute of Fundamental Research, Bengaluru 560089, India}
\author{R. Rajesh}
\email{rrajesh@imsc.res.in}
\affiliation{The Institute of Mathematical Sciences, C.I.T. Campus, Taramani, Chennai 600113, India}
\affiliation{Homi Bhabha National Institute, Training School Complex, Anushakti Nagar, Mumbai 400094, India}

\date{\today}
\begin{abstract}
We study shock propagation in a gas with an initial density $\rho(r)=\rho_0 r^{-\beta}$, driven by a continuous injection of energy, $E(t)\sim t^{\delta}$. We generalize Dokuchaev's exact solution of the Euler equation to an inhomogeneous gas in $d$ dimensions and show that the corresponding energy source is proportional to the local energy density. We also obtain a new exact solution for spatially uniform heating, a driving protocol that is independent of the state of the system. We characterize the crossover from the Euler equation to the Navier--Stokes equation near the shock center, where heat conduction becomes relevant below a length scale that grows as a power law in time, and show that this leads to a core scaling that differs from the front scaling. Although the energy can be injected in infinitely many ways, we show that the core exponents depend on the driving only through a single number, the rescaled entropy production rate at the shock center, and we derive them as functions of $\beta$. Finally, we identify a critical driving for which heat conduction is negligible everywhere, and the Euler equation describes the entire disturbed region. These results are confirmed using event-driven molecular dynamics simulations and numerical integration of the Navier--Stokes equation in one dimension.
\end{abstract}


\maketitle

\section{\label{sec1-Introduction}Introduction}

The propagation of a shock front, and the spatiotemporal evolution of thermodynamic quantities that follows either a one-time release (explosion) or a continuous injection of energy into a compressible medium, is a classical problem in gas dynamics and nonlinear hydrodynamics~\cite{landaubook,barenblatt1996scaling,whitham2011linear}. Such blast waves arise in a wide range of physical contexts, including bomb detonations~\cite{taylor1950formation,taylor1950formation2, jvneumann1963cw,sedov1946}, astrophysical explosions and supernova remnants~\cite{gull1973numerical,cowie1977early,bertschinger1983cosmological,bertschinger1985cosmological,cioffi1988dynamics,ostriker1988astrophysical}, stellar-wind bubbles~\cite{avedisova1972formation,falle1975numerical}, and laser-induced shocks in high-energy-density plasmas~\cite{edwards2001investigation,edens2004study,moore2005tailored}. A central result of blast-wave theory is the emergence of self-similar scaling solutions. For a medium with ambient density $\rho(r)=\rho_0 r^{-\beta}$, where $r$ is the distance from the shock center, and a total energy that grows as $E(t)\sim t^\delta$, dimensional analysis gives a power-law growth of the shock radius, $R(t)\sim t^{\alpha}$, with $\alpha=(2+\delta)/(2+d-\beta)$ in $d$ spatial dimensions~\cite{landaubook,sedov_book,taylor1950formation,taylor1950formation2, jvneumann1963cw,sedov1946, dokuchaev2002self, stanyukovich2016unsteady}. For a homogeneous medium ($\beta=0$) and an instantaneous explosion ($\delta=0$), this scaling was validated by the analysis of the Trinity nuclear test~\cite{taylor1950formation,taylor1950formation2} and by laboratory experiments with high-intensity lasers~\cite{edwards2001investigation,edens2004study,moore2005tailored}.

The spatiotemporal profiles of density, velocity, pressure, and temperature are governed by the conservation laws of mass, momentum, and energy. In the scaling limit ($r,t\to\infty$ with $r t^{-\alpha}$ fixed), viscosity and heat conduction are negligible and the hydrodynamic equations reduce to the Euler equation. In this limit, exact self-similar solutions are known for the explosion problem ($\delta=0$) in both homogeneous~\cite{taylor1950formation,taylor1950formation2,jvneumann1963cw,sedov1946} and radially inhomogeneous ($\beta\neq 0$)~\cite{sedov_book} media. A self-similar solution is also known for continuously driven shocks in homogeneous media, provided the energy is injected in a specific manner~\cite{dokuchaev2002self}. We refer to it as the Dokuchaev solution. In this solution, the source is not specified in advance. Instead, it is fixed by imposing an integral of the self-similar motion, analogous to the one used for the explosion problem~\cite{landaubook}, and it therefore adjusts to the flow. To our knowledge, no exact solution is available for a driving protocol that does not depend on the state of the system.

Large-scale molecular dynamics simulations of hard-sphere gases confirm the growth law $R(t)\sim t^{\alpha}$~\cite{jabeen2010universal}, but show that the Euler predictions for the thermodynamic quantities fail near the shock center~\cite{joy2021shock, joy2021shock3d, kumar2022blast, ganapa2021blast}. The failure can be traced to the behavior of the Euler temperature at the
center, which diverges for the explosion problem and is in general
incompatible with the physical boundary condition $\partial_r T=0$ at $r=0$. Consequently, there exists a crossover length $X(t)\ll R(t)$ below which heat conduction dominates and the Navier--Stokes equation is required. For the explosion problem, this core scaling (scaling near the center), the growth of $X(t)$ together with the behavior of the thermodynamic quantities inside the core, has been analyzed in one~\cite{ganapa2021blast,chakraborti2021blast,kumar2025shock} and two~\cite{singh2023blast} dimensions, and extended to polyatomic gases with rotational degrees of freedom~\cite{taniguchi2025one}.

For continuously driven shocks in homogeneous gases ($\beta=0$), the Navier--Stokes equation was shown to describe the full profile, including the shock center~\cite{kumar2024shock}. The core scaling for the driven system is, however, more subtle than for an explosion. An explosion releases energy at a single point, whereas there are infinitely many ways to inject energy continuously. The front-scaling exponents of the driven system depend only on the growth exponent $\delta$ of the injected energy and are therefore universal. However, it is not obvious whether this universality carries over to the core scaling.

This raises the following questions. Is it possible to find an exact solution of the Euler equation for a driving protocol that does not depend on the state of the system? Is the core scaling near the shock center determined solely by the rate of energy injection, or does it retain a memory of how and where the energy is injected, and if so, how much of the driving protocol does it remember? Are there driving protocols for which heat conduction remains negligible everywhere, so that the Euler equation describes the shock all the way to the center?

In this paper, we address these questions for continuously driven shocks in homogeneous as well as radially inhomogeneous gases. We first generalize the Dokuchaev solution to inhomogeneous gases in $d$ dimensions and show that the corresponding energy source is distributed over the entire disturbed region, with a heating rate at any point proportional to the local energy density. Dokuchaev driving is thus a feedback driving. We then obtain a new exact solution of the Euler equation for spatially uniform heating, the simplest driving protocol that does not depend on the state of the system. This solution exists along a line in parameter space, which in one dimension corresponds to $\delta=1-\beta$. Next, by analyzing the behavior of the Euler solution near the shock center for arbitrary driving, using the condition that there is no mass current at the center, we determine the core scaling exponents. We show that, although there are infinitely many ways of injecting the energy, the core exponents depend on the driving only through a single number $C_A$, the limiting value of the rescaled entropy production rate at the shock center, equivalently the heating rate per unit pressure at the center. Driving protocols with the same $C_A$ form a universality class, and their core scaling is insensitive to all other details of the protocol. The core thus retains a memory of how the energy is injected, but only through $C_A$. We confirm the predicted core scaling in EDMD simulations for four driving protocols: Dokuchaev driving, a driving with $C_A=0$, and two prescribed sources that both heat the center at a finite rate but differ in their profiles, and hence in $C_A$. Finally, we identify a critical driving for which the Euler solution already satisfies the physical boundary conditions at the center, so that heat conduction remains subdominant everywhere, and we confirm that the Euler, Navier--Stokes, and EDMD profiles then coincide over the entire disturbed region.

The remainder of the paper is organized as follows. In Sec.~\ref{sec1-Problemdefinition}, we define the model, review the exact
Euler solution in $d$ dimensions, derive the Dokuchaev driving, and present the
exact solution for uniform heating. Section~\ref{sec:compute} describes the EDMD simulations and the Navier--Stokes equation, and compares both with the Euler solution. In Sec.~\ref{core_expontns_scaling}, we analyze the behavior near the shock center for general driving and identify the universality classes. The resulting core scaling is derived and tested in Sec.~\ref{sec:core_scaling}, and the critical driving is discussed in Sec.~\ref{critical_drive}. Section~\ref{sec8-summary} summarizes our findings and outlines open questions.

\section{\label{sec1-Problemdefinition} Model and exact self-similar solutions}

In this section, we define the model and review the conservation equations together with the boundary conditions imposed by a moving shock front. We then extend Dokuchaev's exact solution~\cite{dokuchaev2002self} to radially
inhomogeneous gases, derive the driving protocol that generates it, and obtain a
second exact solution for spatially uniform heating.

\subsection{Model}

Consider an ideal gas of hard point particles, initially at rest, with a radially inhomogeneous mass density
\begin{align}
\rho(r) = \rho_0 r^{-\beta},
\label{InDens}
\end{align}
where $\rho_0>0$ sets the density scale and $\beta \geq 0$ characterizes the inhomogeneity. Finiteness of the mass enclosed within any finite radius requires $\beta<d$~\cite{sedov_book}.

Energy is injected continuously such that the total energy grows as
\begin{align}
E(t) = E_0 t^{\delta},
\label{EnergyIncrease}
\end{align}
where $E_0>0$ and $\delta\geq 0$ set the strength and the temporal profile of the driving. The case $\delta=0$ corresponds to the explosion problem. The injection may be viewed as a continuum of spatially distributed sources that deposit energy at a local rate $\dot{Q}(r,t)$ per unit volume, thereby generating entropy in the gas. Energy is deposited only in the disturbed region $r\le R(t)$, which consists of the gas that the shock front has already reached. Since this region grows with time, sources at progressively larger distances become active. How the energy is distributed within the disturbed region defines the driving protocol.

The injected energy launches a radially outward shock that separates the moving gas behind the front from the quiescent gas ahead of it. If $\rho_0$, $E_0$, and $t$ are the only relevant dimensional parameters, dimensional analysis fixes the shock radius~\cite{landaubook,sedov_book,stanyukovich2016unsteady}
\begin{align}
R(t) = \Lambda \left( \frac{E_0}{\rho_0} \right)^{\alpha/(2+\delta)} t^{\alpha},
\qquad
\alpha = \frac{2 + \delta}{2 + d - \beta},
\label{frontradius}
\end{align}
where $\Lambda$ is a dimensionless constant determined below.

\subsection{\label{sec2-reviewEE} Conservation equations and boundary conditions}

Since the driving is isotropic, all thermodynamic quantities depend only on the radial coordinate $r$ and time $t$. The density $\rho(r,t)$, radial velocity $u(r,t)$, temperature $T(r,t)$, and pressure $p(r,t)$ obey the conservation laws of mass, momentum, and energy. In the hydrodynamic scaling limit
\[
r, t\to\infty,\quad  \text{with } r\,t^{-\alpha}\ \text{fixed},
\]
viscosity and heat conduction are subdominant to the advective terms, and the dynamics is governed by the Euler equation, which in $d$-dimensional radial geometry reads~\cite{landaubook,barenblatt1996scaling,whitham2011linear,sedov_book,dokuchaev2002self}
\begin{align}
&\partial_t \rho + \partial_r (\rho u) + \frac{(d-1)\rho u}{r} = 0,
\label{masseq}\\
&\partial_t u + u \partial_r u + \frac{1}{\rho} \partial_r p = 0,
\label{momentumeq}\\
& \frac{\rho }{\gamma-1} \left( \partial_t T+u\partial_r T \right) + \frac{p}{r^{d-1}} \partial_r \left( r^{d-1} u\right)  =\dot{Q}(r,t). \label{energyeq_local}
\end{align}
Here
\begin{equation}
\gamma = 1 + \frac{2}{d}
\label{eq:gamma}
\end{equation}
is the adiabatic index of a monatomic ideal gas. The system is closed by the ideal-gas equation of state,
\begin{align}
p =  \rho T,
\label{idealEOS}
\end{align}
with the Boltzmann constant and the particle mass set to unity.

The thermodynamic quantities are discontinuous across the shock front, with jumps given by the Rankine--Hugoniot conditions for a strong shock~\cite{landaubook,whitham2011linear}
\begin{align}
&\rho_1 = \left(\frac{\gamma+1}{\gamma-1}\right)\rho_0 R(t)^{-\beta},
\label{RHdens}\\
&u_1 = \frac{2}{\gamma+1}\dot{R}(t),
\label{RHvel}\\
&p_1 = \frac{2}{\gamma+1}\rho_0 \dot{R}(t)^2 R(t)^{-\beta},
\label{RHpress}
\end{align}
where the subscript $1$ denotes values immediately behind the front.

To seek self-similar solutions, we introduce the similarity variable
\begin{align}
\xi = \frac{r}{R(t)},
\label{rescadist}
\end{align}
and write the thermodynamic quantities and the source in terms of dimensionless scaling functions,
\begin{align}
\rho(r,t) &= \rho_0 r^{-\beta}\widetilde{R}(\xi),
\label{rescadens}\\
u(r,t) &= \frac{r}{t}\widetilde{u}(\xi),
\label{rescavel}\\
T(r,t) &= \frac{r^2}{t^2}\widetilde{T}(\xi),
\label{rescatemp}\\
p(r,t) &= \rho_0 \frac{r^{2-\beta}}{t^2}\widetilde{P}(\xi), \qquad \widetilde{P}=\widetilde{R}\widetilde{T},
\label{rescapres}\\
\dot{Q}(r,t)&= \rho_0\frac{r^{2-\beta}}{t^3} f_D(\xi).\label{defdotQ}
\end{align}
Substituting these into Eqs.~(\ref{masseq})--(\ref{energyeq_local}) yields the coupled ordinary differential equations
\begin{align}
&(\widetilde{u}-\alpha)\frac{\xi}{\widetilde{R}} d_\xi \widetilde{R}
+ \xi d_\xi \widetilde{u}
+ (d-\beta)\widetilde{u} = 0,
\label{idealmassD}\\
&(\widetilde{u}-\alpha)\xi d_\xi\widetilde{u}
+ \xi d_\xi\widetilde{T}
+ \frac{\widetilde{T}}{\widetilde{R}}\xi d_\xi\widetilde{R}
+ (2\!-\!\beta)\widetilde{T}
+ \widetilde{u}^2\! - \!\widetilde{u} = 0,
\label{idealmomentumD}\\
&\widetilde{R}\left[ (\widetilde{u}-\alpha)\xi d_\xi \widetilde{T}+2 \widetilde{T}(\widetilde{u}-1)\right]+(\gamma-1)\left[ d \widetilde{u} + \xi d_\xi \widetilde{u}\right] \widetilde{R}\widetilde{T} \nonumber\\
&\qquad =(\gamma-1)f_D(\xi), \label{idealenergyD}
\end{align}
where $d_\xi\equiv d/d\xi$. In terms of the scaling functions, the Rankine--Hugoniot conditions become boundary conditions at $\xi=1$:
\begin{align}
&\widetilde{R}(1) = \frac{\gamma+1}{\gamma-1},
\label{idealRHmass}\\
&\widetilde{u}(1) = \frac{2\alpha}{\gamma+1},
\label{idealRHpress}\\
&\widetilde{T}(1) = \frac{2\alpha^2(\gamma-1)}{(\gamma+1)^2}.
\label{idealRHenergy}
\end{align}

The remaining unknown, the prefactor $\Lambda$ in Eq.~(\ref{frontradius}), follows from the global energy constraint
\begin{align}
E_0t^\delta
= S_d \int_0^{R(t)}
\left(\frac{1}{2}\rho u^2 + \frac{\rho T}{\gamma-1}\right)
r^{d-1}\,dr,
\label{totenergy}
\end{align}
where $S_d = 2\pi^{d/2}/\Gamma(d/2)$ is the surface area of the $d$-dimensional unit sphere. In scaled variables this gives
\begin{align}
\Lambda =
\left[
S_d \int_0^1
\left(\frac{1}{2}\widetilde{R}\widetilde{u}^2
+ \frac{\widetilde{R}\widetilde{T}}{\gamma-1}\right)
\xi^{d+1-\beta}\,d\xi
\right]^{-\frac{1}{2+d-\beta}}.
\label{resctotenergy}
\end{align}

It is useful to express the source in terms of the entropy production. For an ideal gas, the entropy per particle is
\begin{align}
s =  \frac{1}{\gamma-1}\ln\!\left(\frac{p}{\rho^\gamma}\right),
\end{align}
and Eqs.~(\ref{masseq}) and (\ref{energyeq_local}) give $\rho T(\partial_t s+u\,\partial_r s)=\dot Q$. Defining the entropy production rate $\dot s$ through the entropy balance
\be
\partial_t s+ u\, \partial_r s=\dot{s},
\label{eq:entropyeq}
\ee
the local rate of energy injection per unit volume is
\begin{align}
\dot{Q}(r,t)=\rho T \dot{s}.
\label{sourceE}
\end{align}
It will be convenient below to work with the rescaled entropy production rate
\begin{align}
f(\xi)\equiv t\,\dot s=\frac{f_D(\xi)}{\widetilde{R}(\xi)\widetilde{T}(\xi)}.
\label{def_f}
\end{align}

\subsection{\label{exactSolDok} Dokuchaev's exact solution and Dokuchaev driving}

Equations~(\ref{idealmassD})--(\ref{idealenergyD}) cannot be solved until the source $f_D(\xi)$ is specified. Dokuchaev~\cite{dokuchaev2002self} circumvented specifying the source by imposing, instead of the local energy equation, an integral of self-similar motion. Balancing the energy flux through a sphere that expands self-similarly (i.e., at fixed $\xi$) against the rate at which that sphere sweeps up energy gives~\cite{landaubook,dokuchaev2002self}
\begin{align}
&u\left(\frac{T}{\gamma-1} + \frac{p}{\rho} + \frac{u^2}{2}\right)
= \dot{R}(t)\frac{r}{R(t)}\left(\frac{T}{\gamma-1} + \frac{u^2}{2}\right).
\label{energyeq}
\end{align}
The two sides of Eq.~(\ref{energyeq}) are two representations of the same energy flux per unit mass. The relation has the same form as the integral of motion used for the explosion problem~\cite{landaubook,sedov_book}, and it does not contain the source explicitly. Rather, imposing Eq.~(\ref{energyeq}) implicitly fixes the source: the entropy production rate $\dot{s}$ is then determined self-consistently through the entropy balance, Eq.~(\ref{eq:entropyeq}).

In scaled variables, Eq.~(\ref{energyeq}) is algebraic and gives the temperature explicitly in terms of the velocity,
\begin{align}
&\widetilde{T}
= \frac{(\gamma-1)\widetilde{u}^2(\alpha-\widetilde{u})}
{2(\gamma\widetilde{u}-\alpha)},
\label{exactT}
\end{align}
which replaces the energy equation~(\ref{idealenergyD}). Equations~(\ref{idealmassD}) and (\ref{idealmomentumD}), together with Eq.~(\ref{exactT}) and the boundary conditions~(\ref{idealRHmass})--(\ref{idealRHenergy}), can then be integrated analytically~\cite{dokuchaev2002self,sedov_book,kumar2025shock}.

\begin{widetext}
The solution takes the parametric form, for $A_1\ge 0$,
\begin{align}
&\xi(\widetilde{u})
= \alpha^\alpha 2^{\frac{a_2}{2a_1}}
\frac{\left[g_3(\widetilde{u})\right]^{\frac{\gamma-1}{a_0}}}
{\left[(\gamma+1)\widetilde{u}\right]^{\alpha}}
\left(\frac{g_1(\widetilde{u})}{\alpha b_1}\right)^{\frac{a_4}{2a_1}} 
 \left [ \left( \frac{\sqrt{A_1}+g_2(\widetilde{u})}{\sqrt{A_1}-g_2(\widetilde{u})} \right) \left( \frac{\sqrt{A_1}-g_2(\widetilde{u}(1))}{\sqrt{A_1}+g_2(\widetilde{u}(1))} \right) \right ]^\frac{a_3}{2 a_1\sqrt{A_1}},
\label{exactxi}
\\
&\widetilde{R}(\widetilde{u})
= \alpha
\frac{\left[g_3(\widetilde{u})\right]^{\frac{d-\beta}{a_0}}}
{\alpha-\widetilde{u}}
\left(\frac{g_1(\widetilde{u})}{2\alpha b_1}\right)^{\frac{b_2}{2a_1}} 
\left [ \left( \frac{\sqrt{A_1}+g_2(\widetilde{u})}{\sqrt{A_1}-g_2(\widetilde{u})} \right) \left( \frac{\sqrt{A_1}-g_2(\widetilde{u}(1))}{\sqrt{A_1}+g_2(\widetilde{u}(1))} \right) \right]^\frac{b_3}{2 a_1\sqrt{A_1}},
\label{exactg}
\end{align}
and, for $A_1<0$,
\begin{align}
&\xi(\widetilde{u})
= \alpha^\alpha 2^{\frac{a_2}{2a_1}}
\frac{\left[g_3(\widetilde{u})\right]^{\frac{\gamma-1}{a_0}}}
{\left[(\gamma+1)\widetilde{u}\right]^{\alpha}}
\left(\frac{g_1(\widetilde{u})}{\alpha b_1}\right)^{\frac{a_4}{2a_1}} 
\exp\! \!\left[\frac{a_3}{a_1\sqrt{|A_1|}}
\tan^{-1} \!\! \left[\!\frac{g_2(\widetilde{u}(1))-g_2(\widetilde{u})}{\sqrt{|A_1|}+g_2(\widetilde{u})g_2(\widetilde{u}(1))}\right]
\right],
\label{exactxiL}
\\
&\widetilde{R}(\widetilde{u})
= \alpha
\frac{\left[g_3(\widetilde{u})\right]^{\frac{d-\beta}{a_0}}}
{\alpha-\widetilde{u}}
\left(\frac{g_1(\widetilde{u})}{2\alpha b_1}\right)^{\frac{b_2}{2a_1}} 
\exp\! \!\left[
\frac{b_3}{a_1\sqrt{|A_1|}}
\tan^{-1} \!\! \left[\!\frac{g_2(\widetilde{u}(1))-g_2(\widetilde{u})}{\sqrt{|A_1|}+g_2(\widetilde{u})g_2(\widetilde{u}(1))}\right]
\right].
\label{exactL}
\end{align}
The auxiliary functions and coefficients are
\begin{align}
\begin{split}
&A_1=\alpha^2\!\left[\beta(\gamma-1)-2\gamma+4\right]^2
+4\gamma^2
+4\alpha\!\left[(\beta-2)\gamma^2-(\beta-4)\gamma-2(\gamma-1)d-4\right],\\
&a_0=d-(\beta-2)\gamma-2,\\
&a_1=(d(\gamma-1)+2)\big[d-(\beta-2)\gamma-2\big],\\
&a_2=\alpha(\gamma-1)d^2
-\Big[\alpha\big((\beta-2)\gamma^2-(\beta-4)\gamma-4\big)
-(\gamma-1)\gamma-2\Big]d
-(\beta-2)(\gamma+1)\gamma
-2\alpha\big((\beta-2)\gamma+2\big)-4,\\
&a_3=a_1\big((\beta-2)\gamma-\beta+4\big)\alpha^2
+\Big[
2(\gamma^2-5\gamma+4)d^2
-\beta(\gamma^3-8\gamma^2+5\gamma+2)d \\
&\qquad
+2(\gamma^3-9\gamma^2+16\gamma-12)d
+\beta^2(\gamma-\gamma^3)
+\beta(4\gamma^3-6\gamma^2+6\gamma+4)
-4(\gamma^3-3\gamma^2+6\gamma-4)
\Big]\alpha \\
&\qquad
-2\gamma^2\big(\gamma\beta+\beta+d(\gamma-3)-2\gamma+2\big),\\
&a_4=\alpha(\gamma-1)d^2
-\Big[\alpha\big((\beta-2)\gamma^2-(\beta-4)\gamma-4\big)
+(\gamma-1)\gamma+2\Big]d
+(\beta-2)(\gamma+1)\gamma
-2\alpha\big((\beta-2)\gamma+2\big)+4,\\
&b_1=-\frac{(\gamma-1)\big[\alpha\big((\beta-2)\gamma+\beta-2d\big)+\gamma+1\big]}
{(\gamma+1)^2},\\
&b_2=\beta\big((\beta-2)\gamma^2+\beta\gamma+4\big)
+2d^2-d\big((\beta-2)\gamma^2+(\gamma+2)\beta+4\big),\\
&b_3=(d-\beta)\big((\beta-2)\gamma+\beta-2d\big)
\Big[\alpha\big((\beta-2)\gamma^2-(\beta-4)\gamma-2(\gamma-1)d-4\big)
+2\gamma^2\Big],\\
&g_1(\widetilde{u})=\widetilde{u}^2\big((\gamma-1)d+2\big)
-\widetilde{u}\big(\alpha((\beta-2)\gamma-\beta+4)+2\gamma\big)
+2\alpha,\\
&g_2(\widetilde{u})=2\widetilde{u}\big((\gamma-1)d+2\big)
-\alpha((\beta-2)\gamma-\beta+4)-2\gamma,\\
&g_3(\widetilde{u})=\frac{(\gamma+1)(\gamma\widetilde{u}-\alpha)}
{\alpha(\gamma-1)}.
\end{split}
\end{align}
\end{widetext}

The coefficients depend explicitly on $\beta$ and, through $\alpha$, on $\delta$. For particular values of $\beta$, $a_0$ or $b_1$ vanishes and the solution becomes singular. These values are listed in Table~\ref{table1}. The zero of $a_0$ is independent of $\delta$ and lies inside the physical range $\beta<d$ only for $d=3$, whereas the zero of $b_1$ shifts with $\delta$. Exact solutions at these singular points have been obtained for $(d,\delta)=(3,0)$ in Ref.~\cite{sedov_book}. In this work we restrict ourselves to the generic, non-singular regime.
\begin{table}
\caption{\label{table1}
Values of the inhomogeneity exponent $\beta$ at which the coefficients $a_0$ or $b_1$ vanish, leading to singularities in the analytical solution~(\ref{exactT})--(\ref{exactL}). The zero of $a_0$ does not depend on $\delta$. We list the values for  $b_1=0$  for the explosion ($\delta=0$) and for linear driving ($\delta=1$). A dash means there is no zero in the physical range (i.e., $\beta\ge d$). }
\begin{ruledtabular}
\begin{tabular}{cccc}
 & $\beta\,(d=1)$ & $\beta\,(d=2)$ & $\beta\,(d=3)$ \\
\hline
$a_0$ & $-$ & $-$ & $13/5$ \\
$b_1$ $(\delta=0)$ & $-$ & $4/3$ & $2$ \\
$b_1$ $(\delta=1)$ & $-$ & $-$ & $11/4$
\end{tabular}
\end{ruledtabular}
\end{table}

We now determine the energy source that generates Dokuchaev's solution, which we call Dokuchaev driving. Evaluating Eq.~(\ref{eq:entropyeq}) on the exact solution [Eqs.~(\ref{exactT})--(\ref{exactL})] gives the entropy production rate
\begin{align}
\dot{s} = \frac{\delta}{t}\,
\frac{\widetilde{u}}{\alpha-\widetilde{u}},
\label{exactsourceD}
\end{align}
and hence, from Eq.~(\ref{sourceE}),
\begin{align}
\dot{Q}(r,t)
= \rho_0\,\delta\,
\frac{r^{2-\beta}}{t^3}
\frac{\widetilde{R}\,\widetilde{T}\,\widetilde{u}}
{\alpha-\widetilde{u}}.\label{sourceDok}
\end{align}
Comparing with Eq.~(\ref{defdotQ}), the rescaled Dokuchaev source is
\begin{align}
f_D(\xi) = \frac{\delta \widetilde{R} \widetilde{T}\widetilde{u}}{\alpha-\widetilde{u}}, 
\qquad 
f(\xi)= \frac{\delta \widetilde{u}}{\alpha-\widetilde{u}}\label{source_resc_Dok}
\end{align}
Using Eq.~(\ref{exactT}), $\widetilde u^2/2=\widetilde T(\gamma\widetilde u-\alpha)/
[(\gamma-1)(\alpha-\widetilde u)]$, so that the scaled energy density is
$\widetilde u^2/2+\widetilde T/(\gamma-1)=\widetilde T\,\widetilde u/(\alpha-\widetilde u)$.
Equation~(\ref{sourceDok}) is therefore equivalent to
\begin{align}
\dot Q(r,t)=\frac{\delta}{t}\,e(r,t),\qquad
e=\frac12\rho u^2+\frac{\rho T}{\gamma-1}.
\label{DokFeedback}
\end{align}
Thus, Dokuchaev driving injects energy at a rate proportional to the local energy
density. Integrated over the disturbed region, Eq.~(\ref{DokFeedback}) gives
$dE/dt=\delta E/t$, so that $E\propto t^\delta$, as required.
As expected, the source vanishes for $\delta=0$, where the solution reduces to the classical explosion problem.

\begin{figure}
\includegraphics[width=\columnwidth]{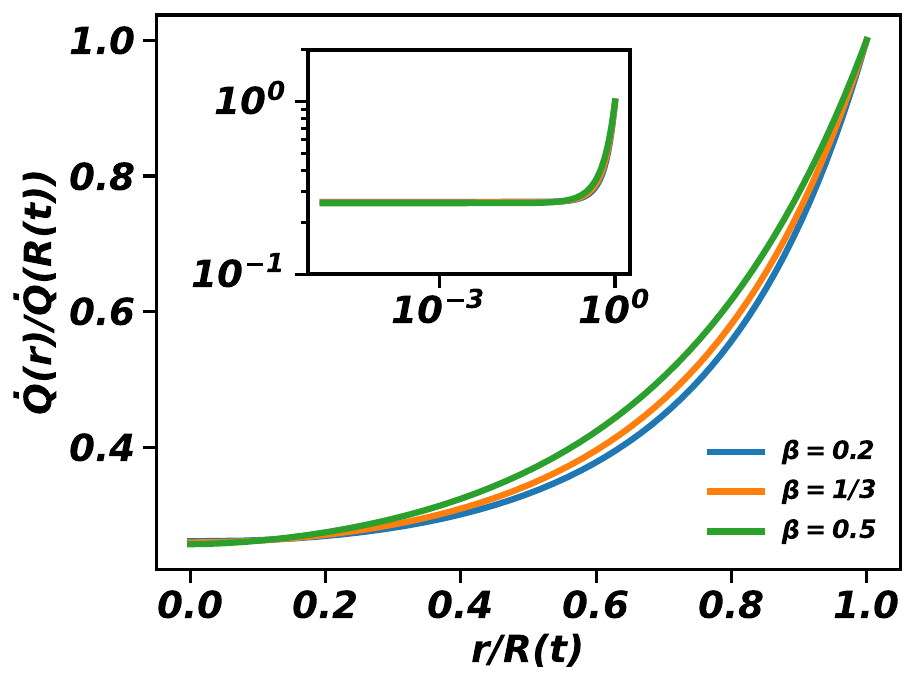}
\caption{Rescaled energy source $\dot Q(r)/\dot Q(R(t))$ for Dokuchaev driving in one dimension, for $\beta=0.2$, $1/3$, and $0.5$ with $\delta=1$. To realize Dokuchaev's solution [Eqs.~(\ref{exactT})--(\ref{exactL})], energy must be injected everywhere between the shock center and the shock front. The source strength approaches a constant near the center and increases toward the front. Inset: the same data on a logarithmic scale.}
\label{source_plot}
\end{figure}

Dokuchaev driving thus corresponds to a continuum of energy sources distributed over the entire disturbed region, rather than a single source at the center. Figure~\ref{source_plot} shows the rescaled profile $\dot Q(r)/\dot Q(R(t))$ as a function of $\xi$ for several values of $\beta$ in $d=1$. The source strength tends to a constant near the center and increases toward the shock front, as emphasized by the logarithmic scale of the inset.

\subsection{\label{exactUniform} Uniform heating: a second exact solution}

In Dokuchaev driving, the heating rate at any point is proportional to the local energy density [Eq.~(\ref{DokFeedback})], so that the driving adjusts to the flow. We now consider a driving protocol that does not depend on the state of the system. The simplest such protocol is a heating rate that is uniform in space inside the disturbed region,
\begin{align}
\dot Q(r,t)=\rho_0\,C_D\,\frac{R(t)^{2-\beta}}{t^3}, \quad r\le R(t),
\label{fD_uniform}
\end{align}
which, from Eq.~(\ref{defdotQ}), corresponds to
\begin{align}
f_D(\xi)=C_D\,\xi^{\beta-2}, \quad 0<\xi\le1.
\label{fD_uniform1}
\end{align}
The time dependence of $\dot Q$ is fixed by self-similarity. Note that, although the source does not depend on the density, velocity, or temperature of the gas, it is not independent of the shock: it acts only inside the disturbed region, and its strength depends on time through the radius $R(t)$ of the shock front. The amplitude $C_D$ is determined below.

We look for a solution in which the rescaled velocity is independent of $\xi$, $\widetilde u(\xi)=u_0$. The Rankine--Hugoniot condition~(\ref{idealRHpress}) then fixes $u_0=2\alpha/(\gamma+1)$. With $\widetilde u$ constant, the mass equation~(\ref{idealmassD}) can be integrated directly and, together with the boundary condition~(\ref{idealRHmass}), gives a power law for the density,
\begin{align}
\widetilde R=\frac{\gamma+1}{\gamma-1}\,\xi^{\theta_R},\qquad
\theta_R=\frac{(d-\beta)u_0}{\alpha-u_0}=\frac{2(d-\beta)}{\gamma-1}.
\label{exactU_R}
\end{align}
The momentum equation~(\ref{idealmomentumD}) is then a linear first-order equation for $\widetilde T$, whose solution is
\begin{align}
&\widetilde T=T_\infty+B\,\xi^{-\theta_T}, \nonumber \\
&\theta_T=\theta_R+2-\beta,\label{exactU_Tgen} \\
&T_\infty=\frac{u_0(1-u_0)}{\theta_T}, \nonumber
\end{align}
where the constant $B=\widetilde T(1)-T_\infty$ is fixed by the boundary condition~(\ref{idealRHenergy}). Substituting Eqs.~(\ref{exactU_R}) and (\ref{exactU_Tgen}) and the source~(\ref{fD_uniform1}) into the energy equation~(\ref{idealenergyD}), and using $\theta_R-\theta_T=\beta-2$, we obtain
\begin{align}
&\frac{\gamma+1}{\gamma-1}\,T_\infty\left[2(u_0-1)+(\gamma-1)d\,u_0\right]\xi^{\theta_R} \nonumber\\
&+\frac{\gamma+1}{\gamma-1}\,B\left[(\alpha-u_0)\theta_T+2(u_0-1)+(\gamma-1)d\,u_0\right]\xi^{\beta-2} \nonumber\\
&\qquad=(\gamma-1)\,C_D\,\xi^{\beta-2}.
\label{exactU_energy}
\end{align}
The first term scales as $\xi^{\theta_R}$ and has no counterpart in the source. It must therefore vanish, and since $T_\infty\neq0$, we obtain
\begin{align}
 u_0=\frac{2}{2+(\gamma-1)d}.
\label{exactU_u0cond}
\end{align}
The second term scales as $\xi^{\beta-2}$, as does the source, and the balance of the two fixes $C_D$ in terms of $B$,
\begin{align}
C_D=\frac{\gamma+1}{(\gamma-1)^2}\,(\alpha-u_0)\,\theta_T\,B,
\label{exactU_CDB}
\end{align}
where we have used Eq.~(\ref{exactU_u0cond}).
This value of $u_0$ is compatible with the Rankine--Hugoniot value $2\alpha/(\gamma+1)$ only if $\alpha=(\gamma+1)/[2+(\gamma-1)d]$. Using $\alpha=(2+\delta)/(2+d-\beta)$, the exact solution therefore exists only along the line
\begin{align}
\delta=\frac{2(\gamma-1)+(3-\gamma)d-(\gamma+1)\beta}{2+(\gamma-1)d}
\label{deltaU}
\end{align}
in the $(\beta,\delta)$ plane. In one dimension with $\gamma=3$, this line is $\delta=1-\beta$.

With $M\equiv2+(\gamma-1)d$ and $K \equiv2(d+\gamma-1)-(\gamma+1)\beta$, the solution is
\begin{align}
\widetilde u&=\frac{2}{M}, \label{exactU_u}\\
\widetilde T&=\frac{\widetilde u(1-\widetilde u)}{\theta_T}
+\frac{2(\gamma-1)\,\delta}{MK}\,\xi^{-\theta_T}, \label{exactU_T}
\end{align}
with $\widetilde R$ given by Eq.~(\ref{exactU_R}). The temperature is positive for $\delta>0$, which corresponds to $\beta<[2(\gamma-1)+(3-\gamma)d]/(\gamma+1)$. Using the value of $B$ from Eq.~(\ref{exactU_T}) in Eq.~(\ref{exactU_CDB}), the amplitude of the source is
\begin{align}
C_D=\frac{2(\gamma+1)\,\delta}{(\gamma-1)M^2}. \label{exactU_CD}
\end{align}

It is worth explaining why $C_D$ is not a free parameter even though the driving is prescribed. In physical units, one specifies the heating rate, $\dot Q=q_0\,t^{\alpha(2-\beta)-3}$ inside the disturbed region. Comparing with Eq.~(\ref{fD_uniform}) and using Eq.~(\ref{frontradius}) for $R(t)$, $q_0=\rho_0 C_D\Lambda^{2-\beta}(E_0/\rho_0)^{(2-\beta)/(2+d-\beta)}$, which relates the three unknowns $C_D$, $\Lambda$ and $E_0$. Two further conditions fix them. First, the scaled equations~(\ref{idealmassD})--(\ref{idealenergyD}), together with the three boundary conditions~(\ref{idealRHmass})--(\ref{idealRHenergy}) at the shock front, contain no free parameter. For an arbitrary value of $C_D$, their solution does not reach the center regularly. It either terminates at a finite $\xi$ where $\widetilde u=\alpha$, which corresponds to an empty cavity whose boundary acts as a piston that does work on the gas, or it develops an inflow at the center that removes mass and energy. Only one value of $C_D$ gives a solution in which all the energy is supplied by the source. This is the condition of global energy balance, $dE/dt=\delta E/t$, which in rescaled variables reads
\begin{align}
\delta\int_0^1\left[\frac{\widetilde R\,\widetilde u^2}{2}+\frac{\widetilde R\,\widetilde T}{\gamma-1}\right]\xi^{d+1-\beta}\,d\xi
=\int_0^1 f_D(\xi)\,\xi^{d+1-\beta}\,d\xi .
\label{energybalance_scaled}
\end{align}
Second, once the scaling functions are known, Eq.~(\ref{resctotenergy}) fixes $\Lambda$. The strength $q_0$ of the heating then only determines $E_0$, and hence the size of the shock at a given time, but not $C_D$, which depends only on the spatial profile of the driving. The same holds for any prescribed driving $f_D(\xi)=C_D\,\xi^{\beta-2}h(\xi)$ (see Table~\ref{tab:CA_profiles} in Sec.~\ref{core_expontns_scaling}).

For the uniform-heating solution, Eq.~(\ref{resctotenergy}) gives
\begin{align}
\Lambda=\left[\frac{2(\gamma+1)\,S_d}{(\gamma-1)\,d\,M^2}\right]^{-\frac{1}{2+d-\beta}}.
\label{exactU_Lambda}
\end{align}
Near the center, the rescaled pressure behaves as
$\widetilde P\to\widetilde P_0\,\xi^{\beta-2}$ with
$\widetilde P_0=2(\gamma+1)\delta/(MK)$, and the rescaled entropy production
rate, Eq.~(\ref{def_f}), tends to
\begin{align}
C_A=\frac{C_D}{\widetilde P_0}=\frac{K}{(\gamma-1)M}
=\frac{2(d-\beta)+(2-\beta)(\gamma-1)}{(\gamma-1)\left[2+(\gamma-1)d\right]}.
\label{exactU_CA}
\end{align}

In one dimension with $\gamma=3$, $\alpha=1$ along the line $\delta=1-\beta$, and the solution takes the simple form
\begin{align}
&\widetilde u=\frac12,\label{UnifUtilde}\\
&\widetilde R=2\,\xi^{1-\beta}, \label{UnifRtilde}\\
&\widetilde T=\frac{1+2(1-\beta)\,\xi^{-(3-2\beta)}}{4(3-2\beta)},\label{UnifTtilde}\\
&\Lambda=2^{\frac{1}{3-\beta}},
\label{exactU_1d}
\end{align}
with $C_D=(1-\beta)/4$ and $C_A=(3-2\beta)/4$. For $\beta=0$ and $\delta=1$,
$\widetilde R=2\xi$ and $\widetilde T=1/12+\xi^{-3}/6$.

\section{\label{sec:compute} Microscopic simulations and Navier--Stokes description}

In this section, we describe the EDMD simulations and the numerical integration of the Navier--Stokes equation, and compare both with the exact Euler solutions of Sec.~\ref{sec1-Problemdefinition} for Dokuchaev driving and for uniform heating.

\subsection{\label{sec3-modelEDMD} Event-driven molecular dynamics simulations}

We test the continuum predictions with event-driven molecular dynamics simulations. All simulations are performed in one dimension with a linearly increasing total energy ($\delta=1$), for which $\alpha=3/(3-\beta)$. For elastic hard-point particles of identical mass, collisions merely exchange velocities, so the gas behaves as a set of non-interacting particles and does not equilibrate locally. To avoid this well-known pathology, we use a bidisperse system with alternating masses $m_1$ and $m_2$, which restores local equilibration and hydrodynamic behavior~\cite{du1995breakdown,hurtado2006breakdown,mendl2017shocks}.

\subsubsection{Model and dynamics}

We consider $N_p$ elastic hard-point particles, labeled $i=1,2,\ldots,N_p$, on a line of length $L$. Particles with odd (even) indices have mass $m_1$ ($m_2$). Since particles cannot pass one another, collisions occur only between nearest neighbors and the ordering of particles is preserved. Between collisions particles move ballistically, and a collision between particles $i$ and $j$ conserves momentum and energy, giving the post-collision velocities
\begin{align}
u_i' &= \frac{(m_i-m_j)u_i+2m_j u_j}{m_i+m_j},\\
u_j' &= \frac{(m_j-m_i)u_j+2m_i u_i}{m_i+m_j}.
\end{align}

Initially all particles are at rest, and the shock center is at $x=L/2$. Particle positions are generated as
\begin{align}
x_i=\frac{L}{2}\left[1+\mathrm{sign}\!\left(i-\frac{N_p}{2}\right) q_i^{\frac{1}{1-\beta}}\right],
\end{align}
where $q_i\in[0,1)$ are independent uniform random numbers, sorted on each side of the center so that particle indices increase with position. Since the cumulative mass within a distance $y$ of the center then scales as $y^{1-\beta}$, this construction yields the inhomogeneous density profile
\begin{align}
\rho(x)=\rho_0 |x-L/2|^{-\beta},
\end{align}
consistent with the continuum initial condition.

Energy is injected by randomly exciting particles at fixed time intervals $\Delta t$. At each driving step, a point is drawn uniformly in the disturbed region $[L/2-R(t),\,L/2+R(t)]$, which extends from the leftmost to the rightmost moving particle, and the particle closest to this point is selected. Equivalently, a distance $r\in(0,R(t)]$ from the center is drawn uniformly, and the left or right side is chosen with equal probability. The velocity of the selected particle is updated stochastically as
\begin{align}
u_i' = u_i + \eta_i,
\end{align}
where  $\eta_i$ is uniformly distributed in
\begin{align}
\eta_i \in \left[-\sqrt{V_0\,\Delta t\,F(\xi)},\;\sqrt{V_0\,\Delta t\,F(\xi)}\right],
\label{eq:noise}
\end{align}
with $\xi=r/R(t)$. Here $V_0$ controls the overall driving strength and $F(\xi)$ its spatial profile. Since $\langle\eta_i\rangle=0$ and $\langle\eta_i^2\rangle=V_0\Delta t F(\xi)/3$, each kick adds on average $\langle m_i\rangle V_0\Delta t F(\xi)/6$ to the kinetic energy, and the accumulated energy is
\begin{align}
E(t)=\left(\frac{m_1+m_2}{12}\right)V_0\,t\int_0^1 F(\xi)\,d\xi,
\label{exact_energyEDMD}
\end{align}
which grows linearly in time, corresponding to $\delta=1$. The corresponding shock radius grows as
\begin{align}
R(t)\sim t^{\frac{3}{3-\beta}}.
\label{RtEdmd}
\end{align}

Since the kick positions are uniform over the disturbed region, the mean injection rate per unit length at distance $r$ from the center is proportional to $F(r/R(t))/[2R(t)]$. To relate $F(\xi)$ to the continuum source, and to use the same profile in the Navier--Stokes equation in Sec.~\ref{sec4-NSE}, we write the local injection rate in $d$ dimensions as
\begin{align}
\dot{Q}(r,t)=\frac{\delta E_0 t^{\delta-1}}{V_d R(t)^d} F(\xi), \label{uniforminjection}
\end{align}
where $V_d=\pi^{d/2}/\Gamma(1+d/2)$ is the volume of the $d$-dimensional unit sphere, and $F$ is normalized such that $d\int_0^1 F(\xi)\,\xi^{d-1}d\xi=1$, so that the total injection rate is $dE/dt=\delta E_0 t^{\delta-1}$. Comparing with Eq.~(\ref{defdotQ}) and using Eq.~(\ref{frontradius}), the EDMD profile is related to the rescaled source by
\begin{align}
F(\xi)=\frac{V_d\,\Lambda^{2+d-\beta}}{\delta}\,\xi^{2-\beta} f_D(\xi).
\label{F_from_fD}
\end{align}

\subsubsection{Driving protocols}

For Dokuchaev driving, Eqs.~(\ref{source_resc_Dok}) and (\ref{F_from_fD}) give
\begin{align}
F(\xi)=
\frac{V_d\,\widetilde{R}\,\widetilde{T}\,\widetilde{u}}
{\alpha-\widetilde{u}}\,
\xi^{2-\beta} \Lambda^{\,2+d-\beta},
\label{F_Dok}
\end{align}
where $\widetilde{R}$, $\widetilde{T}$, and $\widetilde{u}$ are taken from the exact solution of Sec.~\ref{exactSolDok}. This $F$ satisfies the normalization automatically. Since $\widetilde R\widetilde T\widetilde u/(\alpha-\widetilde u)=\widetilde R[\widetilde u^2/2+\widetilde T/(\gamma-1)]$ is the scaled energy density [see the text above Eq.~(\ref{DokFeedback})] and $dV_d=S_d$, the normalization integral $d\int_0^1F\,\xi^{d-1}d\xi$ is identical to the global energy constraint, Eq.~(\ref{resctotenergy}), and therefore equals 1. 

For a prescribed source $f_D=C_D\,\xi^{\beta-2}h(\xi)$, Eq.~(\ref{F_from_fD}) gives $F(\xi)\propto h(\xi)$, and in one dimension the normalization fixes $F(\xi)=h(\xi)/\int_0^1h(\xi')\,d\xi'$. For uniform heating along the line $\delta=1-\beta$, where $V_1=2$ and $\Lambda^{3-\beta}=2$ [Eq.~(\ref{exactU_1d})], this gives
\begin{equation}
 F(\xi)= 1,
 \label{F_uniform}
\end{equation}
and for the nonuniform source with $h(\xi)=1+4\xi^2$,
\begin{equation}
 F(\xi)= \frac{3(1+4\xi^2)}{7}.
 \label{F_h4xi2}
\end{equation}
The driving with $C_A=0$ injects energy only away from the center,
\begin{equation}
 F(\xi)= 2\,\Theta\!\left(\xi-\tfrac12\right),
 \label{F_CA0}
\end{equation}
so that the heating rate vanishes for $\xi<1/2$.

\subsubsection{Numerical details and benchmark}

All EDMD simulations use $N_p=50000$, $L=10000$, $m_1=1$, $m_2=2$, $V_0=0.002$, $\delta=1$, and $\Delta t=11$.

\begin{figure}
\includegraphics[width=\columnwidth]{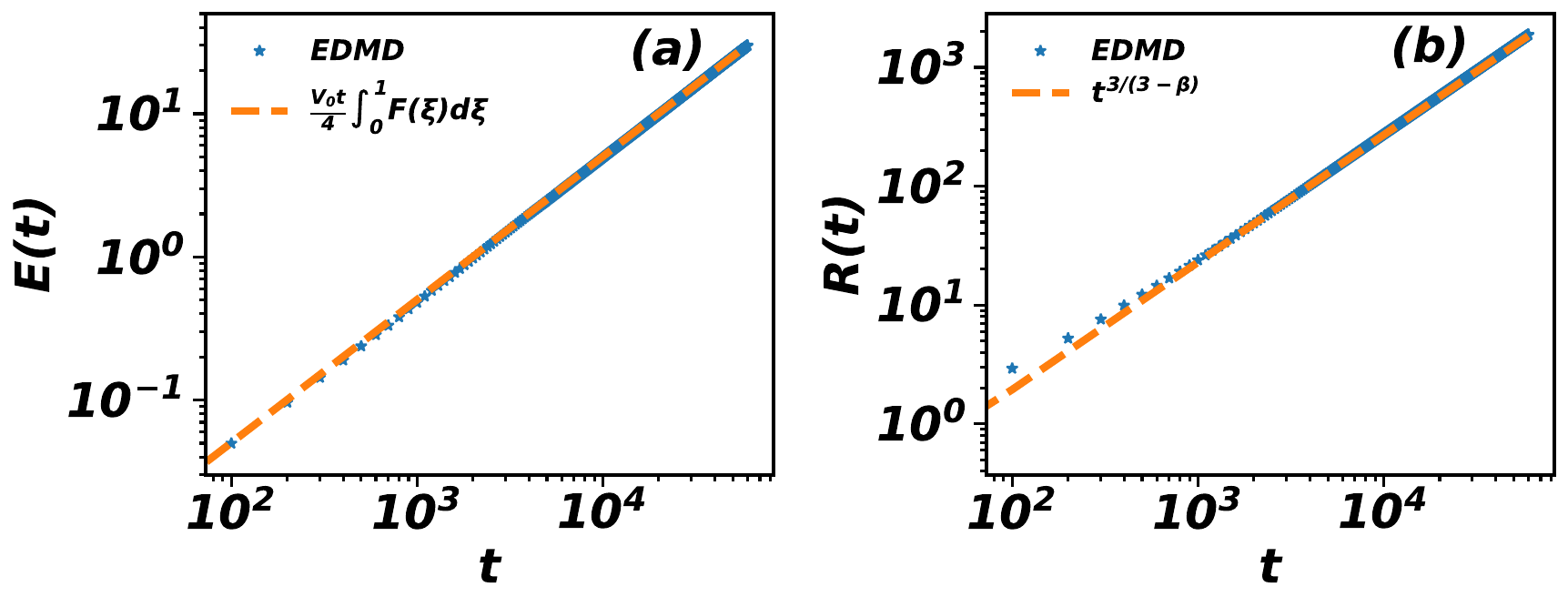}
\caption{Power-law growth of (a) the total energy $E(t)$ and (b) the shock radius $R(t)$ obtained from EDMD simulations for Dokuchaev driving [Eq.~(\ref{F_Dok})] with $\beta=0.2$ and $\delta=1$ in one dimension. Symbols denote EDMD data. The solid curve in (a) is the exact prediction, Eq.~\eqref{exact_energyEDMD}.  The solid line in (b) is the power law~\eqref{RtEdmd}.}
\label{macroQ_plot}
\end{figure}

Figure~\ref{macroQ_plot} benchmarks the simulations for Dokuchaev driving with $\beta=0.2$. The total energy follows Eq.~\eqref{exact_energyEDMD}, and the shock radius grows with the expected exponent~\eqref{RtEdmd}, confirming that the driving is faithfully implemented at the microscopic level.

\subsection{\label{sec4-NSE} Navier--Stokes equation}

To capture the behavior near the center, we include viscous and thermal dissipation through the Navier--Stokes equation. In $d$-dimensional radial coordinates, the conservation equations for mass, momentum, and energy read~\cite{landaubook,whitham2011linear,huang1963statistical,warsi2005fluid}
\begin{widetext}
\begin{align}
&\partial_t\rho + \frac{1}{r^{d-1}}\partial_r(r^{d-1}\rho u) = 0,\label{nse_mass}\\
&\rho \left( \partial_t u + u \partial_r u \right) + \partial_r p  = \frac{1}{r^{d-1}} \partial_r(2\mu r^{d-1} \partial_r u) - \frac{2\mu (d-1)u}{r^2}  + \partial_r\left[ \left( \zeta -\frac{2 \mu}{d}  \right) \frac{1}{r^{d-1}} \partial_r(r^{d-1} u) \right],\label{nse_momentum}\\
& \frac{\rho }{\gamma-1} \left( \partial_t T+u\partial_r T \right) + \frac{p}{r^{d-1}} \partial_r \left( r^{d-1} u\right)  = \frac{1}{r^{d-1}}\partial_r\Big(2 r^{d-1}\mu u  \partial_r u \Big)+ \frac{1}{r^{d-1}}\partial_r\left(r^{d-1} u \left[\zeta-\frac{2 \mu}{d}  \right]  \frac{1}{r^{d-1}}\partial_r\left(r^{d-1} u\right)\right) \nonumber\\
&\qquad\qquad + \frac{1}{r^{d-1}}\partial_r\left(r^{d-1}\lambda \partial_r T \right)
+ \dot{Q}(r,t)\,\Theta\big(r-R(t)\big), \label{nse_energy}
\end{align}
\end{widetext}
where the source $\dot{Q}$ is given by Eq.~(\ref{uniforminjection}) with the same profile $F(\xi)$ as in the EDMD simulations, and the Heaviside function $\Theta$ confines the injection to the disturbed region $r\le R(t)$.

The transport coefficients $\mu$, $\lambda$, and $\zeta$ are the shear viscosity, thermal conductivity, and bulk viscosity, respectively. For monatomic gases in two and three dimensions the bulk viscosity vanishes, whereas in one dimension there is no shear and only the bulk viscosity survives. For hard-core gases we take~\cite{huang1963statistical,reif2009fundamentals,hurtado2016violation}
\begin{align}
\zeta &= \psi C_3  T^{a},~~~~~~ \qquad a=\frac{1}{2},\label{eq4}\\
\lambda &= C_2 \rho^b T^c, ~~~~~ \qquad b=\frac{1}{3}\psi, \qquad c=\frac{1}{2},\label{eq5}\\
\mu &= (1- \psi) C_1  T^{a'},~~~~~ \qquad a'=\frac{1}{2},\label{eq6}
\end{align}
with $\psi=1$ for $d=1$ and $\psi=0$ for $d\ne 1$. The density dependence $\lambda\propto\rho^{1/3}$ in one dimension is an effective description of the anomalous heat conduction of one-dimensional momentum-conserving gases~\cite{hurtado2016violation}. The constants $C_1$, $C_2$, and $C_3$ depend on microscopic details of the gas. 

The Navier--Stokes equation is solved in one dimension using the MacCormack method, which achieves second-order accuracy in both spatial (\(\delta x\)) and temporal (\(\delta \tau\)) discretization~\cite{maccormack1982numerical}. For the numerical integration, we apply the initial conditions \(\rho(x,0)=\rho_0 \vert{}x\vert{}^{-\beta}\), \(u(x,0)=0\), and \(T(x,0)=0\), driving the system via Eqs.~(\ref{uniforminjection}) and (\ref{F_from_fD}) with grid spacings \(\delta x=0.1\) and \(\delta \tau=0.01\). In one dimension the shear viscosity vanishes, so that $C_1$ does not enter. Because the transport coefficients do not have universal values in one dimension, \(C_{2}\) and \(C_{3}\) are treated as free parameters and fitted to the EDMD data. The transport coefficients set the time needed to reach the scaling regime. For small values of $C_2$ and $C_3$, the rescaled numerical solutions converge much more slowly, and reaching the scaling regime requires considerably longer integration times. To keep the computations tractable, we therefore take $C_2$ and $C_3$ of order unity, as in Ref.~\cite{kumar2025shock}.

\subsection{\label{comparison_three_methods}Comparison of the three approaches}

\begin{figure}
\includegraphics[width=\columnwidth]{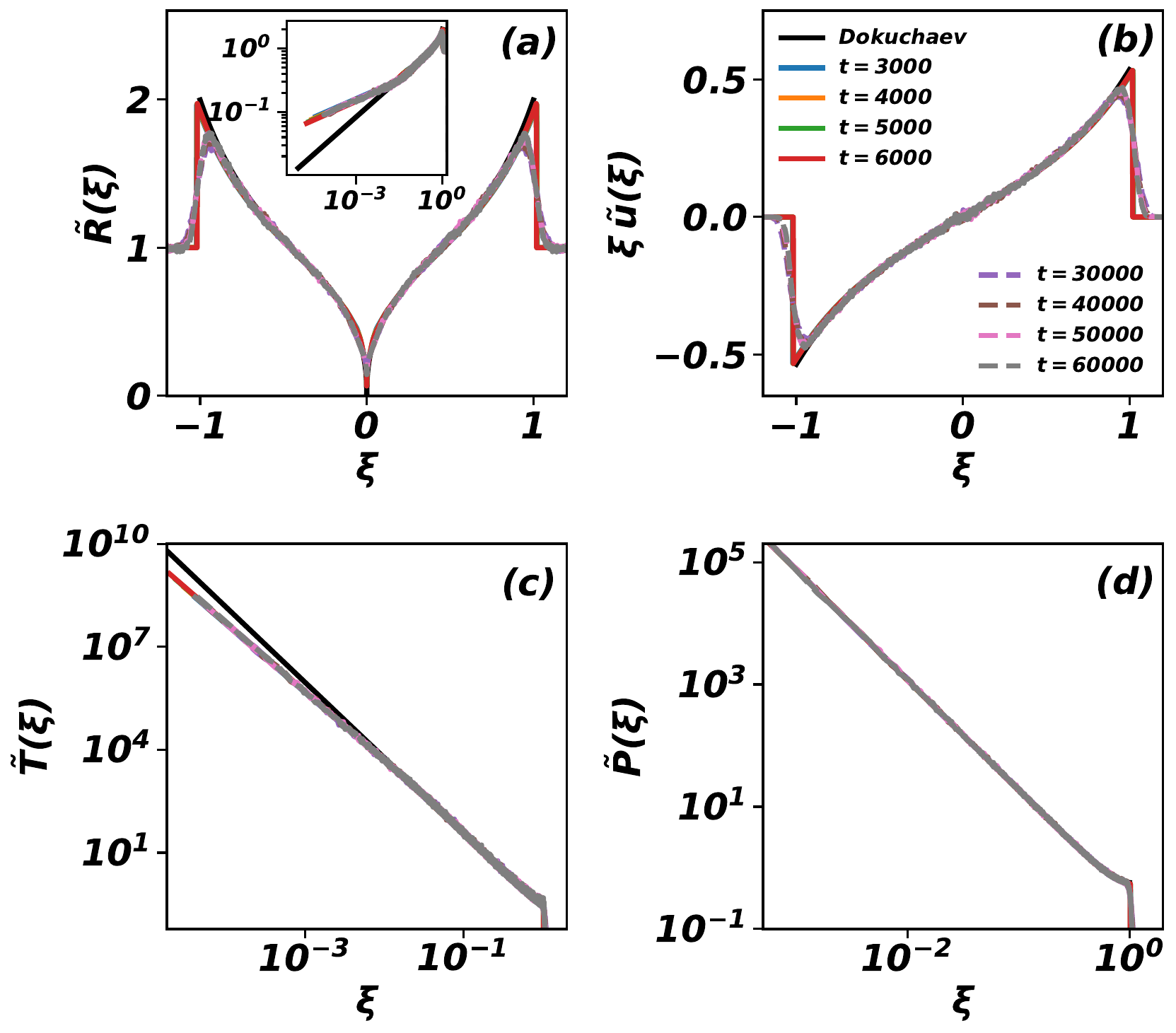}
\caption{Scaling functions for (a) density $\widetilde{R}$, (b) velocity $\widetilde{u}$, (c) temperature $\widetilde{T}$, and (d) pressure $\widetilde{P}$, obtained from the Euler solution (solid black line), EDMD simulations at four different times $t=30000$, $40000$, $50000$, $60000$ (dashed lines), and the Navier--Stokes equation at four different times $t=3000$, $4000$, $5000$, $6000$  (solid colored lines), for Dokuchaev driving [Eq.~(\ref{F_Dok})] with $\beta=0.2$ and $\delta=1$ in one dimension. The parameter values used in the Navier--Stokes equations to fit with EDMD data are $C_2=6$ and $C_3=25$. Insets: the same data on logarithmic scales.}
\label{compare_scaledTQ_plot}
\end{figure}

\begin{figure}
\includegraphics[width=\columnwidth]{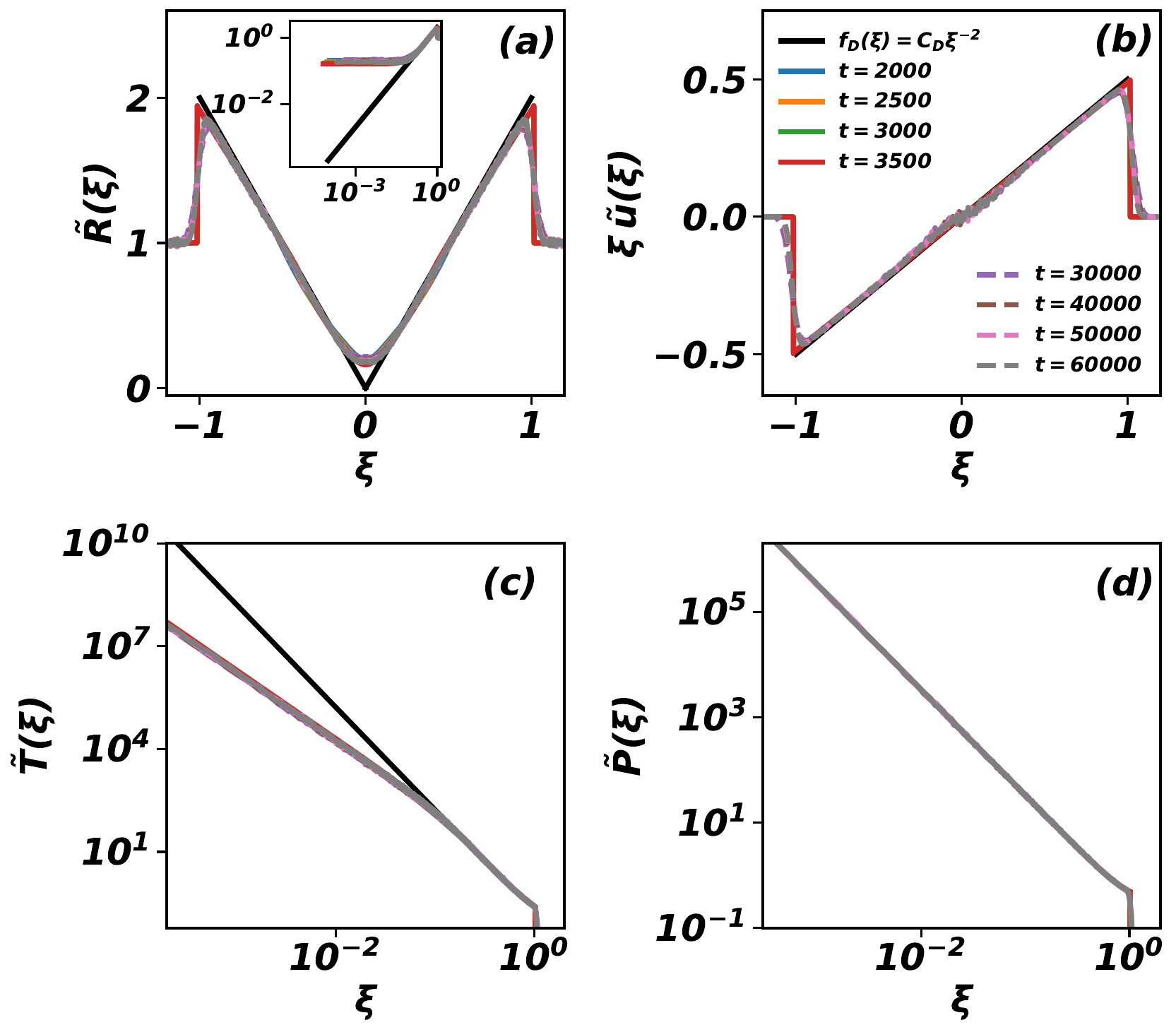}
\caption{Same as Fig.~\ref{compare_scaledTQ_plot}, but for uniform heating of the kind $f_D(\xi)=C_D \xi^{\beta-2}$ [Eq.~(\ref{fD_uniform1})] with $\beta=0$, $\delta=1$ and $C_D=1/4$ in one dimension, with Navier–Stokes data at $t=2000$, $2500$, $3000$, $3500$. The solution of the Euler equation for this driving is given by Eqs.~(\ref{UnifUtilde})--(\ref{UnifTtilde}).  The parameter values used in the Navier--Stokes equations to fit with EDMD data are $C_2=2$ and $C_3=4.5$.} 
\label{compare_scaledTQ_plot_UnDr_hxi1}
\end{figure}

We compare the scaling functions obtained from the Euler solution, the Navier--Stokes equation, and EDMD simulations in one dimension for Dokuchaev driving with $\beta=0.2$ and $\delta=1$ (see Fig.~\ref{compare_scaledTQ_plot}) and uniform heating [Eqs.~(\ref{UnifUtilde})--(\ref{UnifTtilde})] with $\beta=0$ and $\delta=1$ (see Fig.~\ref{compare_scaledTQ_plot_UnDr_hxi1}). Near the shock front, data from all three methods are in excellent agreement. Close to the center, however, the rescaled density $\widetilde{R}$ and temperature $\widetilde{T}$ from EDMD and Navier--Stokes differ significantly from the Euler solution. Both EDMD and Navier--Stokes display the same power laws, $\widetilde{R}\sim\xi^{\beta}$ and $\widetilde{T}\sim\xi^{-2}$, whereas the Euler solution predicts different exponents [Eqs.~(\ref{UnifRtilde})--(\ref{UnifTtilde}) for uniform heating, and Eqs.~\eqref{asy_G} and \eqref{asy_Z} below for Dokuchaev driving]. In contrast, the rescaled pressure $\widetilde{P}$ is in excellent agreement with the Euler solution over the entire range of $\xi$.

These observations have the same physical interpretation as for the explosion problem~\cite{joy2021shock, ganapa2021blast, kumar2025shock}. Heat conduction flattens the temperature profile near the center, enforcing $\partial_r T=0$, so that $T(r,t)\approx T(0,t)$ and, from Eq.~(\ref{rescatemp}), $\widetilde{T}\sim\xi^{-2}$. Since the pressure is already nearly uniform in the Euler solution near the center, the density $\rho=p/T$ also becomes a constant, which by Eq.~(\ref{rescadens}) gives $\widetilde{R}\sim\xi^{\beta}$. Heat conduction thus modifies $\rho$ and $T$ separately, but leaves their product, the pressure, unchanged.

We find that this discrepancy persists for all values of $\beta$ except a critical value $\beta=\beta_c$, at which the Euler solution itself satisfies the boundary conditions at the center. For general $\beta$, the Euler equation therefore captures the dynamics near the front but not the structure of the core, whereas the Navier--Stokes equation, which includes heat conduction, reproduces the EDMD profiles over the whole domain. For noncritical driving, heat conduction dominates near the center while advection dominates near the front. Their competition introduces a core length scale distinct from $R(t)$, which we analyze in Secs.~\ref{core_expontns_scaling} and \ref{sec:core_scaling}.

\section{\label{core_expontns_scaling} Behavior of the Euler solution near the center for general driving}

We now analyze the behavior of the Euler solutions as $\xi\to0$ and classify the possible asymptotic power laws. These asymptotic classes determine the universality classes of core scaling discussed in Sec.~\ref{sec:core_scaling}.

\subsection{\label{Asymptotic_Dok} Dokuchaev driving}

The limit $\xi\to0$ of Eq.~(\ref{exactxi}) can be reached in several ways: $\widetilde{u}\to 0$ or $\infty$, $g_1(\widetilde{u})\to0$, $g_3(\widetilde{u})\to 0$, or $g_2(\widetilde{u})\to \pm \sqrt{A_1}$. Requiring the scaling functions to be single valued over $0<\xi\le1$ and the temperature~(\ref{exactT}) to remain positive leaves two possibilities, selected by the sign of $a_0$.

For $a_0>0$, $g_3(\widetilde{u})\to 0$ as $\xi\to0$, i.e., $\widetilde{u}\to\alpha/\gamma$, with $\widetilde{u}\in[\alpha/\gamma,\,2\alpha/(\gamma+1)]$ throughout the disturbed region, $0<\xi\le1$. The Dokuchaev solution then behaves as
\begin{align}
\widetilde{u}-\frac{\alpha}{\gamma}
&\sim   \xi^{\frac{a_0}{\gamma-1}},
\label{asy_V}\\
\widetilde{R}
&\sim \xi^{\frac{d-\beta}{\gamma-1}},
\label{asy_G}\\
\widetilde{T}
&\sim \xi^{-\frac{a_0}{\gamma-1}},
\label{asy_Z}
\end{align}
with $a_0=d-2+(2-\beta)\gamma$. These exponents depend on $\beta$ but not on the driving exponent $\delta$. For $\beta=0$ they reduce to those of the classical explosion problem~\cite{joy2021shock3d,joy2021shock,singh2023blast}, and for general $\beta$ the power law behaviors are shown in Ref.~\cite{kumar2025shock}. 

\begin{figure}
\includegraphics[width=\columnwidth]{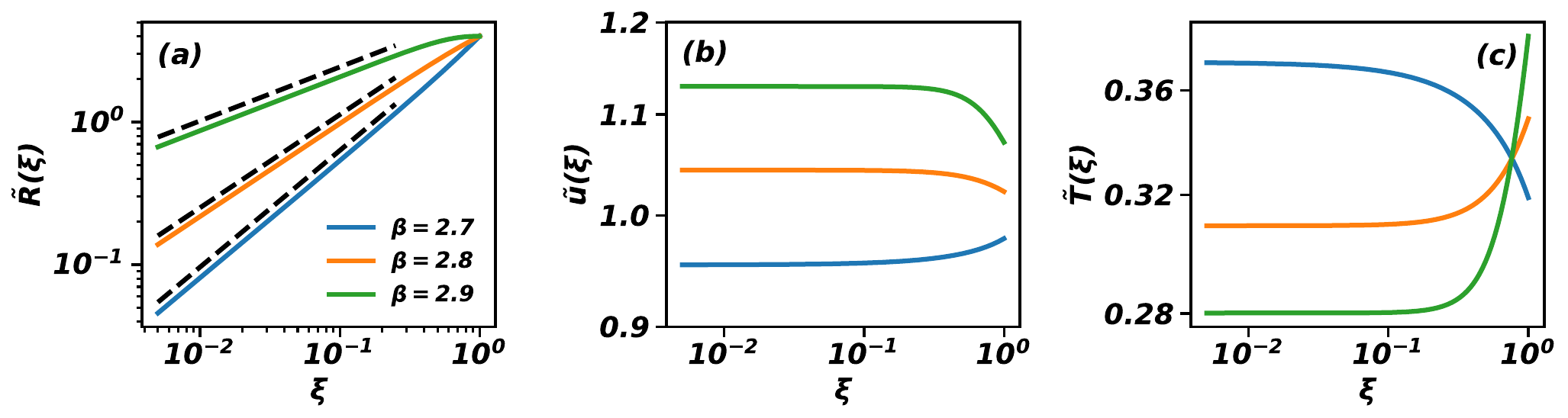}
\caption{Scaling functions of Dokuchaev's solution in three dimensions for $\beta>13/5$ ($a_0<0$): (a) density $\widetilde{R}(\xi)$, (b) velocity $\widetilde{u}(\xi)$, and (c) temperature $\widetilde{T}(\xi)$. For this case, the velocity and temperature approach finite constants near the center [Eqs.~(\ref{asy_V3dg}) and (\ref{asy_Z3dg})], while the density remains a power law. Both axes are logarithmic and the black dashed lines show the power laws from Eq.~(\ref{asy_G3dg}). }
\label{negThetaUD}
\end{figure}

For $a_0<0$, which within the physical range $\beta<d$ occurs only in three dimensions for $\beta>13/5$ (Table~\ref{table1}), the naive exponents in Eqs.~(\ref{asy_V}) and (\ref{asy_Z}) would change sign. Instead, the solution switches to the branch $g_2 (\widetilde{u})\to \sqrt{A_1}$, with asymptotic behavior
\begin{align}
\widetilde{u}-u_0'
&\sim   \xi^{\frac{2 a_1 \sqrt{A_1}}{a_4\sqrt{A_1}-a_3}},
\label{asy_V3dg}\\
\widetilde{R}
&\sim \xi^{\frac{b_2 \sqrt{A_1}-b_3}{a_4\sqrt{A_1}-a_3}},
\label{asy_G3dg}\\
\widetilde{T}-\widetilde{T}_0'
&\sim \xi^{\frac{2 a_1 \sqrt{A_1}}{a_4\sqrt{A_1}-a_3}},
\label{asy_Z3dg}
\end{align}
where
\begin{equation}
u_0'=\frac{\sqrt{A_1}+\alpha[(\beta-2)(\gamma-1)+2]+2\gamma}{2d(\gamma-1)+4}
\end{equation}
is the root of $g_2(u_0')=\sqrt{A_1}$, and $\widetilde{T}_0'=\widetilde{T}(u_0')$ from Eq.~(\ref{exactT}). As shown in Fig.~\ref{negThetaUD}, both the rescaled velocity and temperature then approach finite constants at the center, while the density remains a power law.

\subsection{General driving}

We now determine the behavior near the center for an arbitrary driving. In this case, there is no exact solution available to extract the $\xi\to 0$ behavior, as for the Dokuchaev driving or for the explosion problems~\cite{joy2021shock, joy2021shock3d,kumar2024shock,kumar2025shock}. Instead, we will work with the conservation equations in the limit $\xi \to 0$, and look for power-law solutions to the scaling functions.
It is convenient to write Eqs.~(\ref{idealmassD})--(\ref{idealenergyD}) in
terms of the logarithmic derivatives $L_R\equiv\xi\,d_\xi\ln\widetilde R$ and
$L_T\equiv\xi\,d_\xi\ln\widetilde T$. Dividing the energy equation by
$\widetilde R\widetilde T$ and using Eq.~(\ref{def_f}),
\begin{align}
&(\widetilde u-\alpha)L_R+\xi d_\xi\widetilde u+(d-\beta)\widetilde u=0,
\label{coreMass}\\
&(\widetilde u-\alpha)\xi d_\xi\widetilde u
 +\widetilde T\,(L_T+L_R+2-\beta)+\widetilde u^2-\widetilde u=0,
\label{coreMom}\\
&(\widetilde u-\alpha)L_T+2(\widetilde u-1)
 +(\gamma-1)(d\widetilde u+\xi d_\xi\widetilde u)=\nonumber\\
 &(\gamma-1)f(\xi).
\label{coreEne}
\end{align}
Given $\widetilde u$, Eq.~(\ref{coreMass}) determines
$\widetilde R$, Eq.~(\ref{coreEne}) determines $\widetilde T$, and
Eq.~(\ref{coreMom}) is a consistency condition for the validity of the form of $\widetilde u$. A vanishing logarithmic
derivative, however, does not fix the form of a field: $L_R\to0$ allows
$\widetilde R\to$ const, and $L_T\to0$ allows $\widetilde T\to$ const. These
possibilities are treated separately below.

The mass flux at the center provides some constraints on the solution to the Euler equation. The mass flux through a sphere of radius $r=\xi R(t)$ is given by $S_d r^{d-1} \rho(r, t) u (r,t)= S_d \rho_0 R(t)^{d-\beta} \Phi(\xi)/t$, where \be
\Phi(\xi) = \xi^{d-\beta}\widetilde R\,\widetilde u.
\ee
Since no mass is injected or removed at the center (no mass sink/source), $\Phi(0)=0$. This implies that when the solutions take the power law forms $\widetilde{u} \sim \xi^{\theta_u}$ and $\widetilde{R} \sim \xi^{\theta_R}$ as $\xi \to 0$, then
\be
\theta_R+\theta_u+d-\beta>0.
\label{eq:exponent-inequality}
\ee

Multiplying Eq.~(\ref{coreMass}) by
$\xi^{d-\beta-1}\widetilde R$ gives the exact relation
\begin{align}
\frac{d\Phi}{d\xi}=\alpha\,\xi^{d-\beta}\frac{d\widetilde R}{d\xi},
\label{fluxid}
\end{align}
For a finite mass near the center, $\xi^{d-\beta}\widetilde R\to0$, and integrating
Eq.~(\ref{fluxid}) by parts gives, without any assumption on the form of the
fields,
\be
\widetilde u(\xi)=\alpha\left[1-\frac{m(\xi)}{\xi^{d-\beta}\widetilde R(\xi)}\right],
\label{uidentity}
\ee
where
\be
m(\xi) = (d-\beta)\int_0^\xi s^{d-\beta-1}\widetilde R(s)\,ds .
\label{uidentity1}
\ee
Two consequences follow. First, since $m(\xi) >0$, we obtain $\widetilde u<\alpha$ everywhere. Second, the
central velocity is set by the density profile: if
$\widetilde R\sim\xi^{\theta_R}$ (up to slowly varying factors), then
$\widetilde u\to u_0$ with
\begin{align}
u_0=\frac{\alpha\theta_R}{\theta_R+d-\beta}. \label{asyArbMass}
\end{align}
In particular $u_0=0$ if and only if $\widetilde R$ tends to a constant.

Accordingly, three cases can be distinguished as $\xi\to0$:
(i) $\widetilde u\to u_0+a_u\xi^{\theta_u}$ with $u_0\neq0$ and $\theta_u>0$,
(ii) $\widetilde u\to a_u\xi^{\theta_u}$ with $\theta_u>0$,
(iii) $\widetilde u\to a_u\xi^{\theta_u}$ with $\theta_u<0$.

\emph{Case (iii): diverging velocity.} The terms proportional to $a_u\xi^{\theta_u}$
dominate Eq.~(\ref{coreMass}), leading to $L_R= -\theta_u -d+\beta$, which has the solution $\widetilde{R} \sim \xi^{\theta_R}$ with $\theta_R= -\theta_u -d+\beta$. This violates the strict inequality Eq.~(\ref{eq:exponent-inequality}), implying that the mass flux at the center is non-zero. The solution has a point source ($a_u>0$) or sink
($a_u<0$) of mass at the center, in contradiction with $\Phi(0)=0$.
Equivalently, Eq.~(\ref{uidentity}) shows that $\widetilde u$ cannot diverge
when $\Phi(0)=0$. Case (iii) is therefore excluded, independently of the driving
and of the behavior of $\widetilde T$.

\emph{Case (i): finite velocity.} Here $\xi d_\xi\widetilde u\to0$, and
Eq.~(\ref{coreMass}) gives $L_R\to\theta_R=(d-\beta)u_0/(\alpha-u_0)\neq0$,
which is Eq.~(\ref{asyArbMass}). Since $u_0\neq0$, $\widetilde R$ is a genuine
power law. For $f(\xi)\to C_A$, Eq.~(\ref{coreEne}) gives $L_T\to\sigma$, with
\begin{align}
\sigma=\frac{(\gamma-1)C_A-2(u_0-1)-(\gamma-1)d\,u_0}{u_0-\alpha}.
\end{align}
Three sub-cases arise.

(i-a) $\sigma<0$: $\widetilde T\sim\xi^{-\theta_T}$ diverges with
$\theta_T=-\sigma>0$. Equation~(\ref{coreMom}) is then satisfied only if
\begin{align}
\theta_T=\theta_R-\beta+2, \label{asyArbMom}
\end{align}
i.e., the pressure is asymptotically uniform,
\begin{align}
\widetilde P=\widetilde R\,\widetilde T\to\widetilde P_0\,\xi^{\beta-2},
\quad
p(r\to0,t)=\rho_0\,\widetilde P_0\,\frac{R(t)^{2-\beta}}{t^2},
\label{P0def}
\end{align}
independent of $r$. The scaled central pressure $\widetilde P_0$ is not
determined by the local analysis, instead it is fixed by the solution as a whole.
The energy equation reads
\begin{align}
-\theta_T(u_0-\alpha)+u_0[d(\gamma-1)+2]-2=(\gamma-1)C_A. \label{asyArbEne}
\end{align}
Solving Eqs.~(\ref{asyArbMass}), (\ref{asyArbMom}) and (\ref{asyArbEne}),
\begin{align}
u_0 &= \frac{(\gamma-1)C_A+\alpha d-\delta}{\gamma d}, \label{asyu_arb1}\\
\theta_R &= \frac{(d-\beta)\left[(\gamma-1)C_A+\alpha d-\delta\right]}
{(\gamma-1)(\alpha d-C_A)+\delta}, \label{asyR_arb1}\\
\theta_T &= \theta_R+2-\beta. \label{asyT_arb1}
\end{align}
The exponents depend on the driving only through $C_A$: all driving protocols with the
same $C_A$ belong to the same universality class, irrespective of the remaining
details of their spatial profile. The branch requires $u_0\neq0$, i.e.,
$C_A\neq(\delta-\alpha d)/(\gamma-1)$, and $\theta_T>0$. In addition,
$\theta_R+d-\beta=(d-\beta)\alpha/(\alpha-u_0)$. Therefore, a finite mass near the
center ($u_0<\alpha$) requires
\begin{align}
C_A<C_A^{\max}=\alpha d+\frac{\delta}{\gamma-1}. \label{CAmax}
\end{align}

For Dokuchaev driving, Eqs.~(\ref{exactsourceD}) and (\ref{def_f}) with
$\widetilde u\to\alpha/\gamma$ give
\begin{align}
C_A=\frac{\delta}{\gamma-1}, \label{asy_classDok}
\end{align}
and Eqs.~(\ref{asyu_arb1})--(\ref{asyT_arb1}) reduce to
\begin{align}
u_0 &= \frac{\alpha}{\gamma}, \label{asyu_arb}\\
\theta_R &= \frac{d-\beta}{\gamma-1}, \label{asyR_arb}\\
\theta_T &= \frac{d-2+\gamma(2-\beta)}{\gamma-1}, \label{asyT_arb}
\end{align}
which coincide with the exponents of the exact solution,
Eqs.~(\ref{asy_V})--(\ref{asy_Z}). The condition $\theta_T>0$ is $a_0>0$, so
for $a_0<0$ Dokuchaev's solution cannot be on this branch (see (i-b) below).

For driving protocols with vanishing entropy production at the center, $C_A=0$,
\begin{align}
u_0 &= \frac{\alpha d-\delta}{\gamma d}, \label{asyu_C0}\\
\theta_R &= \frac{(d-\beta)(\alpha d-\delta)}{(\gamma-1)\alpha d+\delta}, \label{asyR_C0}\\
\theta_T &= \theta_R+2-\beta, \label{asyT_C0}
\end{align}
which defines a universality class distinct from that of Dokuchaev driving.

(i-b) $\sigma=0$: $\widetilde T\to T_0$. Equation~(\ref{coreEne}) then fixes
the central velocity, Eq.~(\ref{coreMass}) the density exponent, and
Eq.~(\ref{coreMom}) the central temperature. With
$N\equiv2+(\gamma-1)C_A$ and $M\equiv2+(\gamma-1)d$,
\begin{align}
u_0&=\frac{N}{M}, \label{caseib_u0}\\
\theta_R&=\frac{(d-\beta)N}{\alpha M-N}, \label{caseib_R}\\
T_0&=\frac{u_0(1-u_0)}{\theta_R+2-\beta}
=\frac{(\gamma-1)(d-C_A)\,N\,(\alpha M-N)}{M^2\left[(d-2)N+(2-\beta)\alpha M\right]}.
\label{caseib_T0}
\end{align}
Scaled velocity and temperature both tend to constants while the density remains a
power law. The branch requires $u_0<\alpha$ ($N<\alpha M$) and $T_0>0$. At
$\theta_T=0$ in Eq.~(\ref{asyT_arb1}), the values of $u_0$ in
Eqs.~(\ref{asyu_arb1}) and (\ref{caseib_u0}) coincide: branch (i-b) joins
branch (i-a) where the divergence of $\widetilde T$ disappears. This is the
behavior of Dokuchaev's solution for $a_0<0$
[Eqs.~(\ref{asy_V3dg})--(\ref{asy_Z3dg})]: with $C_A=\delta u_0/(\alpha-u_0)$,
Eq.~(\ref{caseib_u0}) is a quadratic in $u_0$ whose physical root is $u_0'$.

(i-c) $\sigma>0$: $\widetilde T\to0$. Equation~(\ref{coreMom}) then requires
$u_0=1$, corresponding to a cold core in ballistic expansion, $u\simeq r/t$, with
$\theta_R=(d-\beta)/(\alpha-1)$, which needs $\alpha>1$, and
$\sigma=(\gamma-1)(d-C_A)/(\alpha-1)>0$, which needs $C_A<d$.

\emph{Case (ii): vanishing velocity.} By Eq.~(\ref{uidentity}),
$\widetilde R\to R_0$, a constant. Equation~(\ref{coreEne}) gives
$L_T\to-[2+(\gamma-1)C_A]/\alpha<0$ for any $C_A\ge0$, so $\widetilde T$
diverges, and Eq.~(\ref{coreMom}) requires $\theta_T=2-\beta$. The two
conditions are compatible only for the single value
$C_A=(\delta-\alpha d)/(\gamma-1)$, at which $u_0$ in Eq.~(\ref{asyu_arb1})
vanishes. Case (ii) is the corresponding limit of case (i-a), with
$\theta_R\to0$ and $\theta_T\to2-\beta$. For generic driving, case (ii) does
not occur.

 \emph{Classes in terms of the source.} The analysis above is in
terms of $f=f_D/(\widetilde R\widetilde T)$, which involves the solution itself.
In terms of the prescribed source, let $f_D(\xi)\to C_D\,\xi^{\theta}$ as
$\xi\to0$. From Eq.~(\ref{defdotQ}),
\begin{align}
\dot Q(r,t)\to\rho_0\,C_D\,\frac{R(t)^{2-\beta-\theta}}{t^3}\,r^{\,2-\beta+\theta},
\label{Qdot_center}
\end{align}
so the heating rate vanishes, stays finite or diverges at the center according
to whether $\theta>\beta-2$, $\theta=\beta-2$ or $\theta<\beta-2$. On branch (i-a), Eq.~(\ref{P0def}) gives $f\to C_D\,\xi^{\theta-\beta+2}/\widetilde P_0$. The three
possibilities give three different behaviors.

(1) \emph{Vanishing heating at the center}, $\theta>\beta-2$. Then $C_A=0$,
whatever the amplitude and the profile of the source, and the exponents are
given by Eqs.~(\ref{asyu_C0})--(\ref{asyT_C0}). This class is universal in the
strict sense: the behavior at the center does not depend on the driving at all.

(2) \emph{Finite heating at the center}, $\theta=\beta-2$, i.e.,
$\dot Q(0,t)=\rho_0C_DR(t)^{2-\beta}/t^3$. Using Eqs.~(\ref{asyArbMass}) and
(\ref{asyArbMom}), the energy equation reduces to
\begin{align}
\widetilde P_0\left[\gamma d\,u_0+\delta-\alpha d\right]=(\gamma-1)\,C_D,
\label{corePressure}
\end{align}
which is the pressure equation $dp/dt+\gamma(du_0/t)\,p=(\gamma-1)\dot Q(0,t)$
for a core of uniform pressure in homologous expansion. Comparison with
Eq.~(\ref{asyu_arb1}) gives
\begin{align}
C_A=\frac{C_D}{\widetilde P_0}=\lim_{r\to0}\frac{t\,\dot Q(r,t)}{p(r,t)},
\label{CA_physical}
\end{align}
the heating rate at the center per unit pressure. The exponents depend on the
driving only through $C_A$, but Eq.~(\ref{corePressure}) is a single relation
between $u_0$ and the central pressure $\widetilde P_0$, which is fixed by the
solution as a whole. For a prescribed source, $C_A$ is therefore not
determined by the behavior of the source at the center: sources that behave in
the same way at the center but have different profiles lead to different $C_A$
and hence to different exponents (Table~\ref{tab:CA_profiles}). As discussed in Sec.~\ref{exactUniform}, the strength of the source is free, but it only sets $E_0$. The
scaled amplitude $C_D$, which measures the source in units of the energy it
produces, is then fixed by the global energy balance $dE/dt=\delta E/t$,
equivalently by requiring that the solution has no point source or sink of
energy at the center. Changing the strength of the source changes $E_0$, and
hence $R(t)$, but not $C_D$, $\widetilde P_0$ or $C_A$, which depend only on
the shape of the profile. $C_A$ is fixed by the driving alone
when the heating is proportional to the local pressure, $\dot Q=c_c\,p/t$, which
gives $C_A=c_c$. Dokuchaev driving is of this type: by Eq.~(\ref{DokFeedback}) the heating
rate is proportional to the local energy density, and since the
kinetic energy is negligible at the center, $C_A=\delta/(\gamma-1)$
[Eq.~(\ref{asy_classDok})]. For a prescribed source, $C_A$ can be obtained in
simulations directly from Eq.~(\ref{CA_physical}).

(3) \emph{Divergent heating at the center}, $\theta<\beta-2$. Then $f\to\infty$.
Since $\widetilde u<\alpha$, Eq.~(\ref{coreEne}) gives $L_T\to-\infty$, so
$\widetilde T$ grows faster than any power of $1/\xi$. Equation~(\ref{coreMom})
then requires $L_R\to+\infty$, so that $m(\xi)/[\xi^{d-\beta}\widetilde R]\to0$
and, by Eq.~(\ref{uidentity}), $\widetilde u\to\alpha$. The core is hot and
evacuated, and the scaling functions are not power laws. Such driving protocols lie outside the
universality classes. If, in addition, $2-\beta+\theta\le-d$, the injected
power $\int\dot Q\,r^{d-1}dr$ diverges at the center and the driving is
unphysical.

\begin{table}
\caption{\label{tab:CA_profiles} Central entropy production rate $C_A$ for
sources $f_D=C_D\,\xi^{-2}h(\xi)$ with $h(0)=1$, so that all have the same behavior
at the center, $\dot Q(0,t)\neq0$, in one dimension with $\beta=0$, $\gamma=3$
and $\delta=1$. The strength of the source only sets $E_0$. For each profile $h(\xi)$ the
scaled amplitude $C_D$ is fixed by the global energy balance. $C_D$, $\widetilde P_0$, $C_A$ and $u_0$
therefore depend only on $h(\xi)$, and are obtained by integrating
Eqs.~(\ref{idealmassD})--(\ref{idealenergyD}), and $u_0$ agrees with
Eq.~(\ref{asyu_arb1}).}
\begin{ruledtabular}
\begin{tabular}{lcccc}
$h(\xi)$ & $C_D$ & $\widetilde P_0$ & $C_A$ & $u_0$\\
\hline
$1$          & 0.2500 & 0.3333 & 0.7500 & 0.5000\\
$1+4\xi^2$   & 0.0844 & 0.2520 & 0.3348 & 0.2232\\
$1+\xi$      & 0.1531 & 0.3019 & 0.5075 & 0.3383\\
$1-0.8\xi$   & 0.4993 & 0.4038 & 1.2364 & 0.8244
\end{tabular}
\end{ruledtabular}
\end{table}

The exact solution for uniform heating, Sec.~\ref{exactUniform}, is an example
of case (2). It lies on branch (i-a), with $u_0$, $\theta_R$ and $\theta_T$ given
by Eqs.~(\ref{exactU_u})--(\ref{exactU_T}). These coincide with
Eqs.~(\ref{asyu_arb1})--(\ref{asyT_arb1}) evaluated at the value of $C_A$ in
Eq.~(\ref{exactU_CA}), which is fixed by the solution as a whole, as discussed
above. Together with Dokuchaev's solution, it provides a second exactly
solvable universality class.

\section{\label{sec:core_scaling} Core scaling}

For noncritical driving (see Sec.~\ref{critical_drive}), heat conduction dominates the Euler terms near the shock center, whereas the Euler terms dominate near the front. The crossover occurs at a core length scale $r=X(t)$ at which the advective and conductive contributions to the energy balance are comparable,
\begin{align}
\frac{\rho T}{t} \sim \frac{\lambda T}{r^2}.
\end{align}
Using the asymptotic forms of branch (i-a), $\widetilde R\sim\xi^{\theta_R}$ and $\widetilde T\sim\xi^{-\theta_T}$ with the exponents of Eqs.~(\ref{asyR_arb1}) and (\ref{asyT_arb1}), i.e., $\rho\sim r^{\theta_R-\beta}t^{-\alpha\theta_R}$ and $T\sim r^{2-\theta_T}t^{\alpha\theta_T-2}$, together with Eq.~(\ref{eq5}), we obtain
\begin{align}
X(t) \sim t^{\theta_X}, \label{pow_X}
\end{align}
with
\begin{align}
\theta_X =
\frac{1+\alpha\theta_R(1-b)+(\alpha \theta_T-2)c}
{2+(\theta_R-\beta)(1-b)+(\theta_T-2)c},
\end{align}
where $b$ and $c$ enter through the expression of heat conductivity given in Eq.~(\ref{eq5}). 

The core length modifies the scaling of the thermodynamic quantities near the center. Evaluating the asymptotic Euler forms at $r\sim X(t)$ and introducing $\xi' = r/X(t)$, the core scaling forms are
\begin{align}
&\rho(r,t) = t^{(\theta_R-\beta)\theta_X-\alpha \theta_R}\,
\widetilde{R}'(\xi'), \label{coreRescR}\\
&u(r,t) = t^{\theta_X-1}\,
\widetilde{u}'(\xi'), \label{coreRescu}\\
&T(r,t) = t^{(2-\theta_T)\theta_X+\alpha\theta_T-2}\,
\widetilde{T}'(\xi'), \label{coreRescT}
\end{align}
where $\widetilde{R}'$, $\widetilde{u}'$, and $\widetilde{T}'$ are core scaling functions. Near the front, the Euler dynamics yields the standard front scaling
\begin{align}
&\rho(r,t) = t^{-\alpha\beta}\,
\widetilde{R}''(\xi), \label{frontRescR}\\
&u(r,t) = t^{\alpha-1}\,
\widetilde{u}''(\xi), \label{frontRescu}\\
&T(r,t) = t^{2(\alpha-1)}\,
\widetilde{T}''(\xi), \label{frontRescT}
\end{align}
with $\xi=r/R(t)$ and front scaling functions $\widetilde{R}''$, $\widetilde{u}''$, and $\widetilde{T}''$. Because the core exponents depend on $\theta_R$ and $\theta_T$, and hence on $C_A$, the universality classes identified in Sec.~\ref{core_expontns_scaling} translate directly into universality classes of core scaling.
\begin{figure}
\includegraphics[width=\columnwidth]{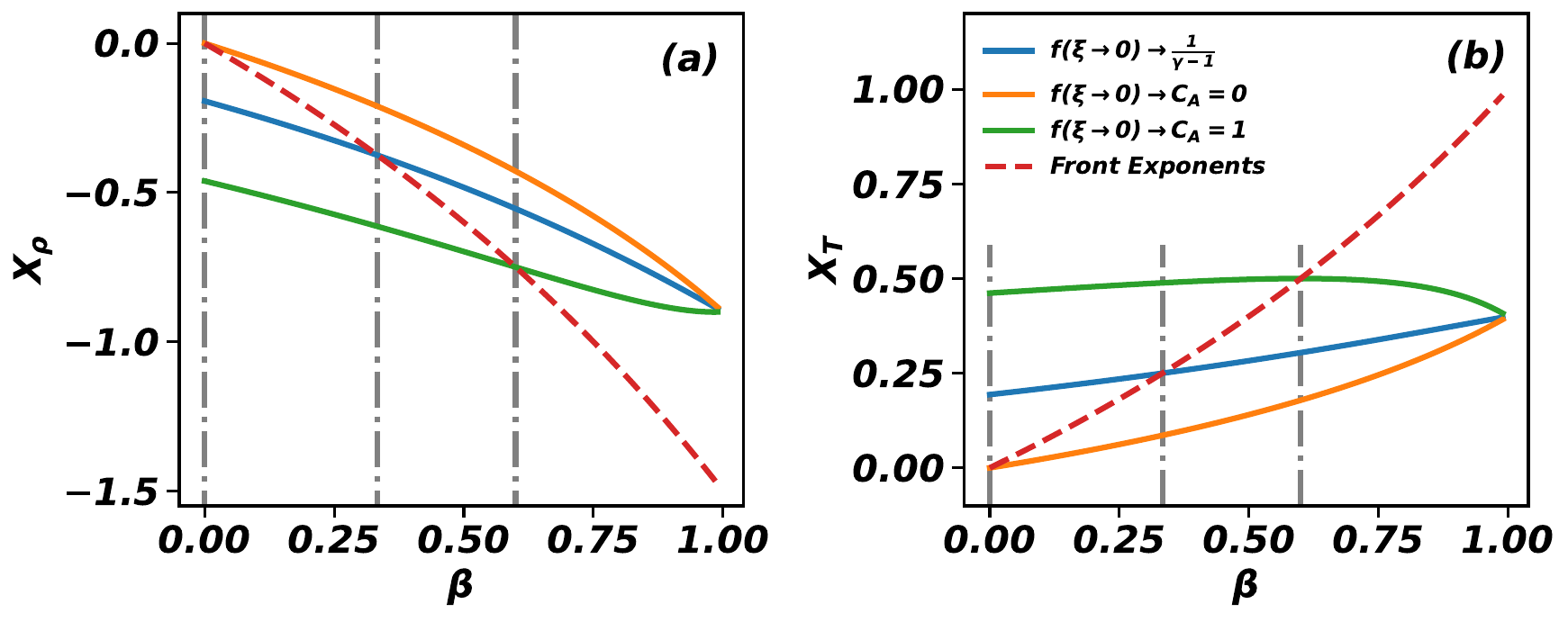}
\caption{Growth exponents of (a) the central density, $\rho\sim t^{X_\rho}$, and (b) the central temperature, $T\sim t^{X_T}$, as functions of $\beta$ for three driving protocols, Dokuchaev driving [$C_A=1/2$, Eq.~(\ref{asy_classDok})] and driving protocols with $C_A=0$ and $C_A=1$, with $\delta=1$ in one dimension. Solid lines: core scaling exponents [Eqs.~(\ref{coreRescR})--(\ref{coreRescT})]; dashed lines: front scaling exponents [Eqs.~(\ref{frontRescR})--(\ref{frontRescT})]. Vertical dashed lines mark the critical values at which the two coincide: $\beta_c=0$ ($C_A=0$), $\beta_c=1/3$ (Dokuchaev), and $\beta_c=3/5$ ($C_A=1$), in agreement with Eq.~(\ref{betac_1d}). At these points the Euler equation describes the shock over the entire domain.}
\label{core_scale_exp}
\end{figure}

To compare the two regimes, front and core, we define the exponents $X_\rho$ and $X_T$ through the growth of the central density and temperature,
\begin{align}
\rho(r\to0,t) &\sim t^{X_\rho},\\
T(r\to0,t) &\sim t^{X_T}.
\end{align}
Figure~\ref{core_scale_exp} shows these exponents as functions of $\beta$ for $\delta=1$ in one dimension, as predicted by the core scaling~(\ref{coreRescR})--(\ref{coreRescT}) and by the front scaling~(\ref{frontRescR})--(\ref{frontRescT}), for three driving protocols: Dokuchaev driving [Eq.~(\ref{asy_classDok}), $C_A=1/2$], and driving protocols with $C_A=0$ and $C_A=1$. The density exponent $X_\rho$ decreases monotonically with $\beta$. The temperature exponent $X_T$ increases with $\beta$ for $C_A=0$ and for Dokuchaev driving, but varies only weakly, and not monotonically, for $C_A=1$.  The core and front exponents coincide at a single value $\beta=\beta_c$ for each driving, which is the critical point discussed in Sec.~\ref{critical_drive}.
\begin{figure}
\includegraphics[width=\columnwidth]{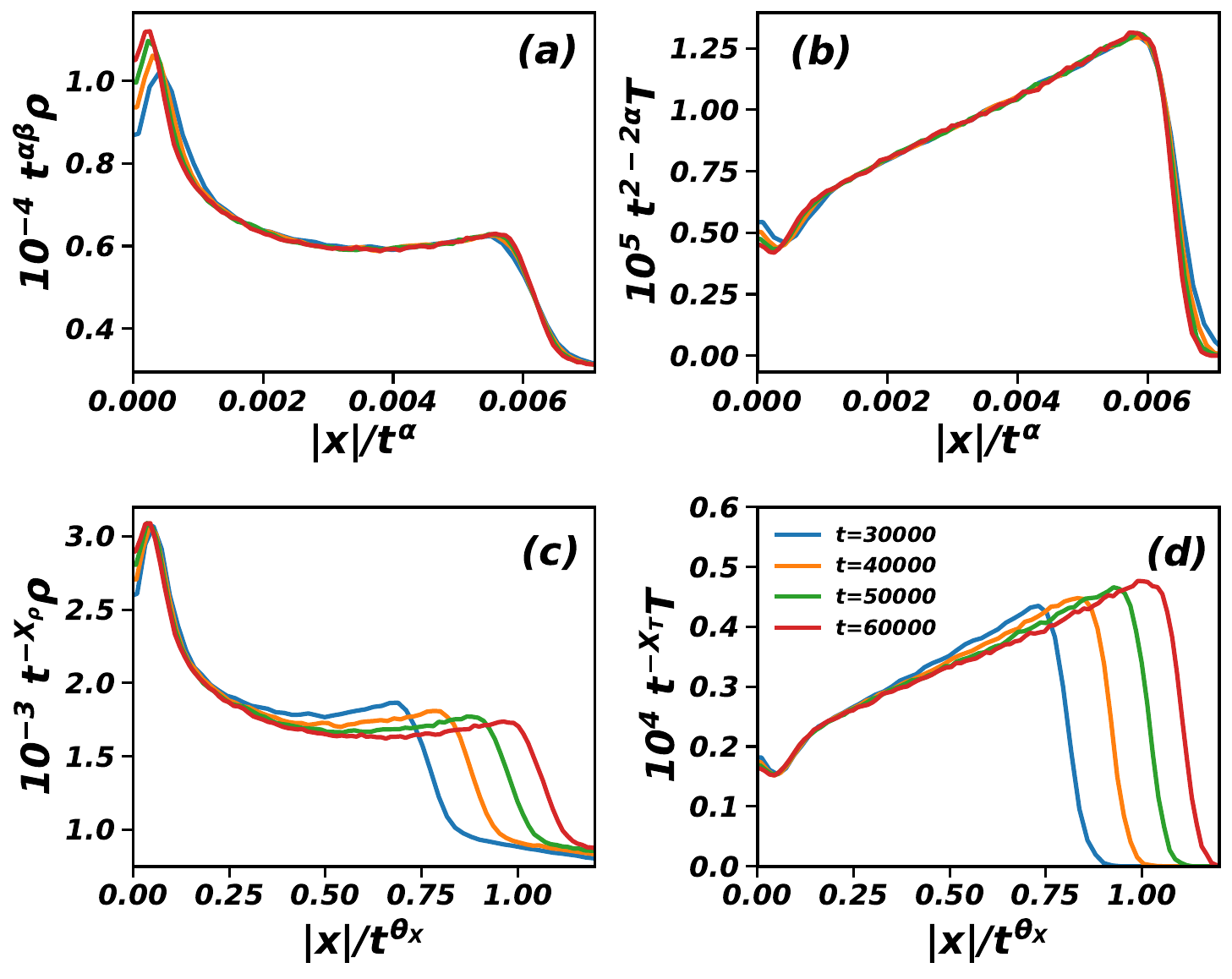}
\caption{ Data from EDMD simulations in one dimension  at different times for Dokuchaev driving [Eq.~(\ref{F_Dok})] with $\beta=0.5$ and $\delta=1$.
(a) Density and (b) temperature rescaled with the front scaling laws
[Eqs.~(\ref{frontRescR})--(\ref{frontRescT})], against $|x|/t^{\alpha}$.
(c) Density and (d) temperature rescaled with the core scaling laws
[Eqs.~(\ref{coreRescR})--(\ref{coreRescT})], against $|x|/t^{\theta_X}$, with
$\theta_X=0.732$, $X_\rho=-0.483$ and $X_T=0.283$. The data for different times collapse onto one curve near the front in (a), (b) and in the core region in (c), (d).}
\label{core_scale_expDok}
\end{figure}
\begin{figure}
\includegraphics[width=\columnwidth]{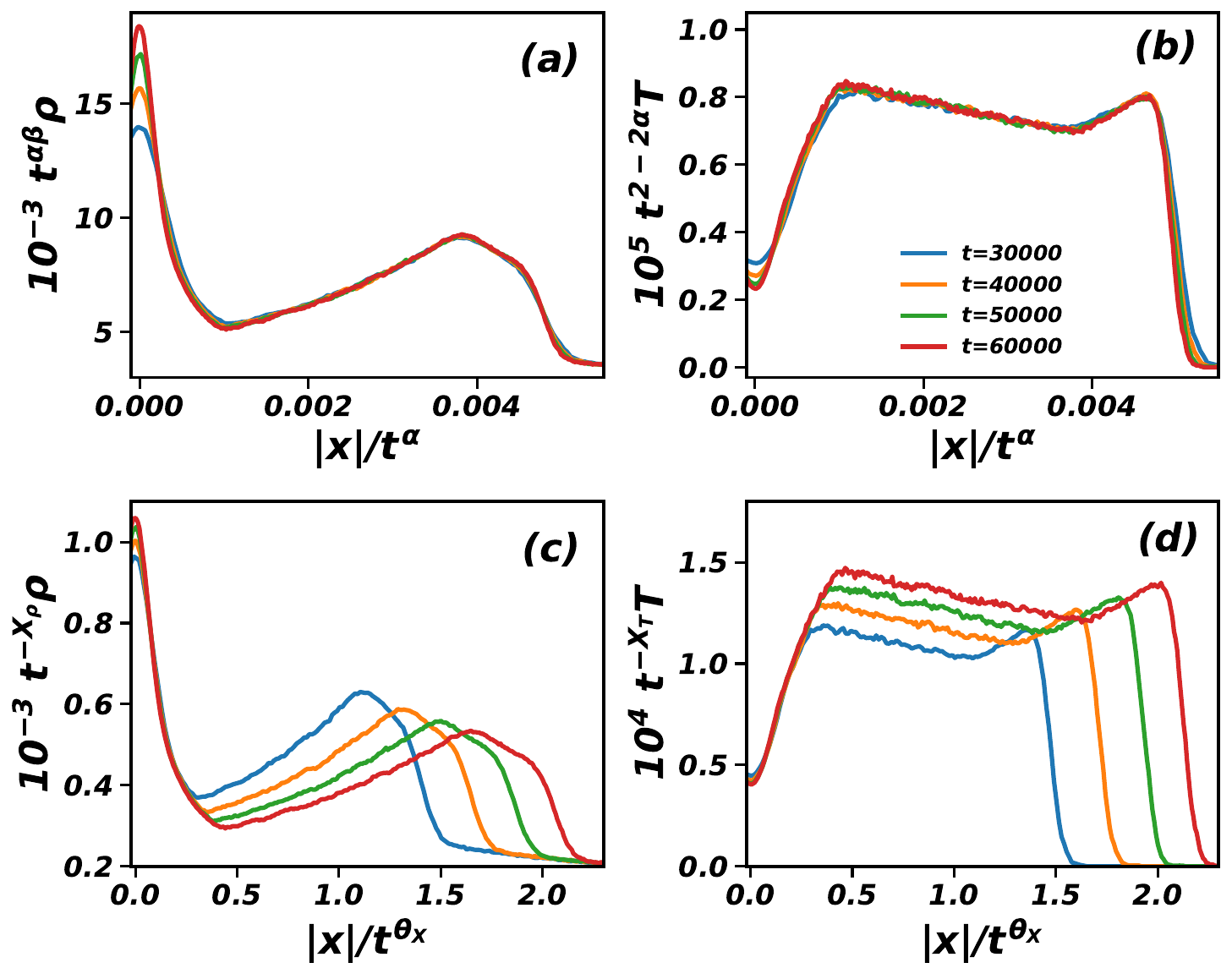}
\caption{ Same as Fig.~\ref{core_scale_expDok}, but for a driving with $C_A=0$,
implemented in EDMD by kicking only particles in $1/2\le\xi<1$ [Eq.~(\ref{F_CA0})]. Core exponents: $\theta_X=0.649$, $X_\rho=-0.341$ and $X_T=0.141$.}
\label{core_scale_exp0}
\end{figure}

\begin{figure}
\includegraphics[width=\columnwidth]{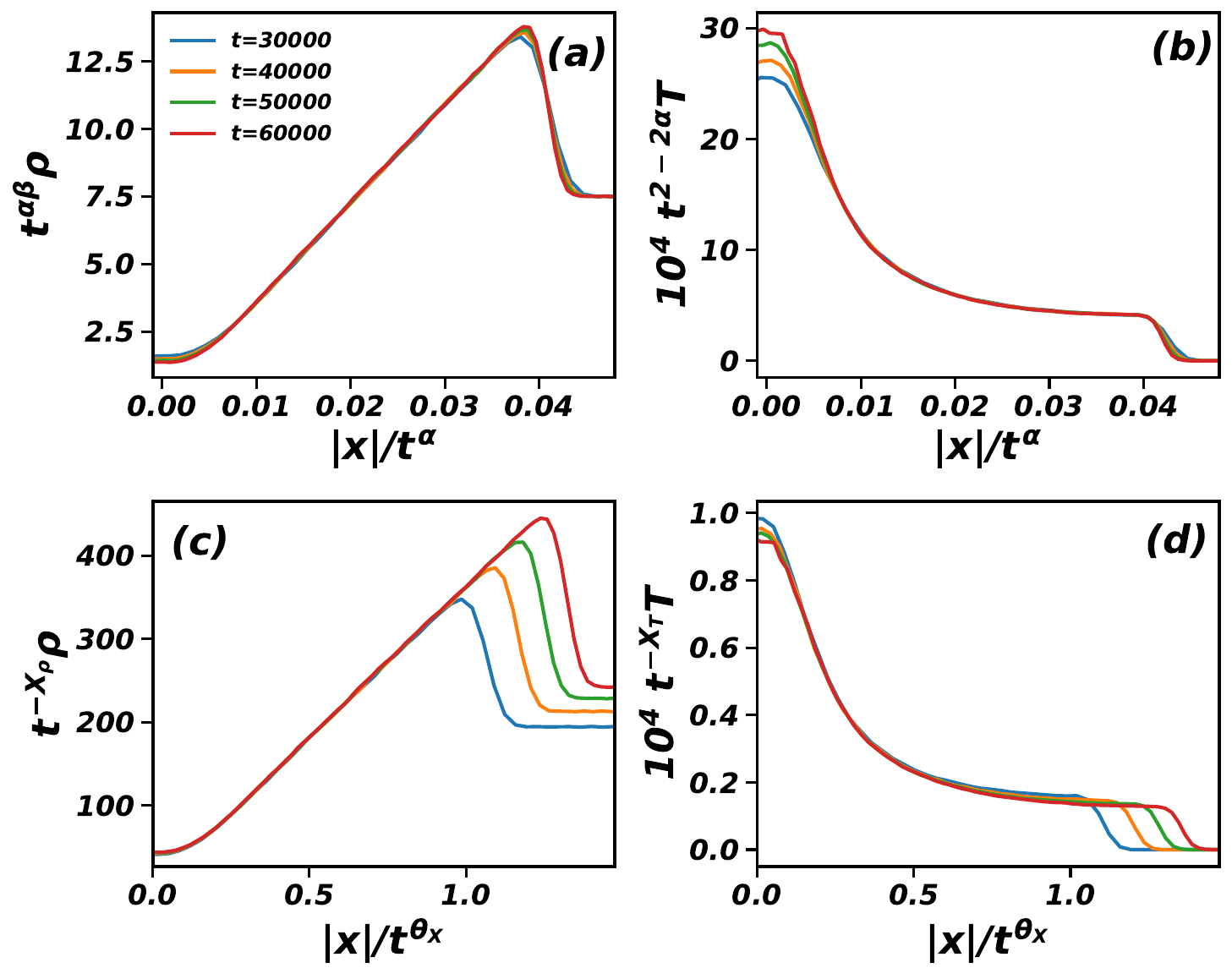}
\caption{Same as Fig.~\ref{core_scale_expDok}, but for uniform heating,
$f_D(\xi)=C_D\,\xi^{\beta-2}$ with $C_D=1/4$, at $\beta=0$ and $\delta=1$
(Table~\ref{tab:CA_profiles}, $C_A=3/4$). Core exponents: $\theta_X=13/19$,
$X_\rho=-6/19$ and $X_T=6/19$. For $\beta=0$ the front scaling factors are
$t^{\alpha\beta}=t^{2-2\alpha}=1$.}
\label{core_scale_hxi1}
\end{figure}

\begin{figure}
\includegraphics[width=\columnwidth]{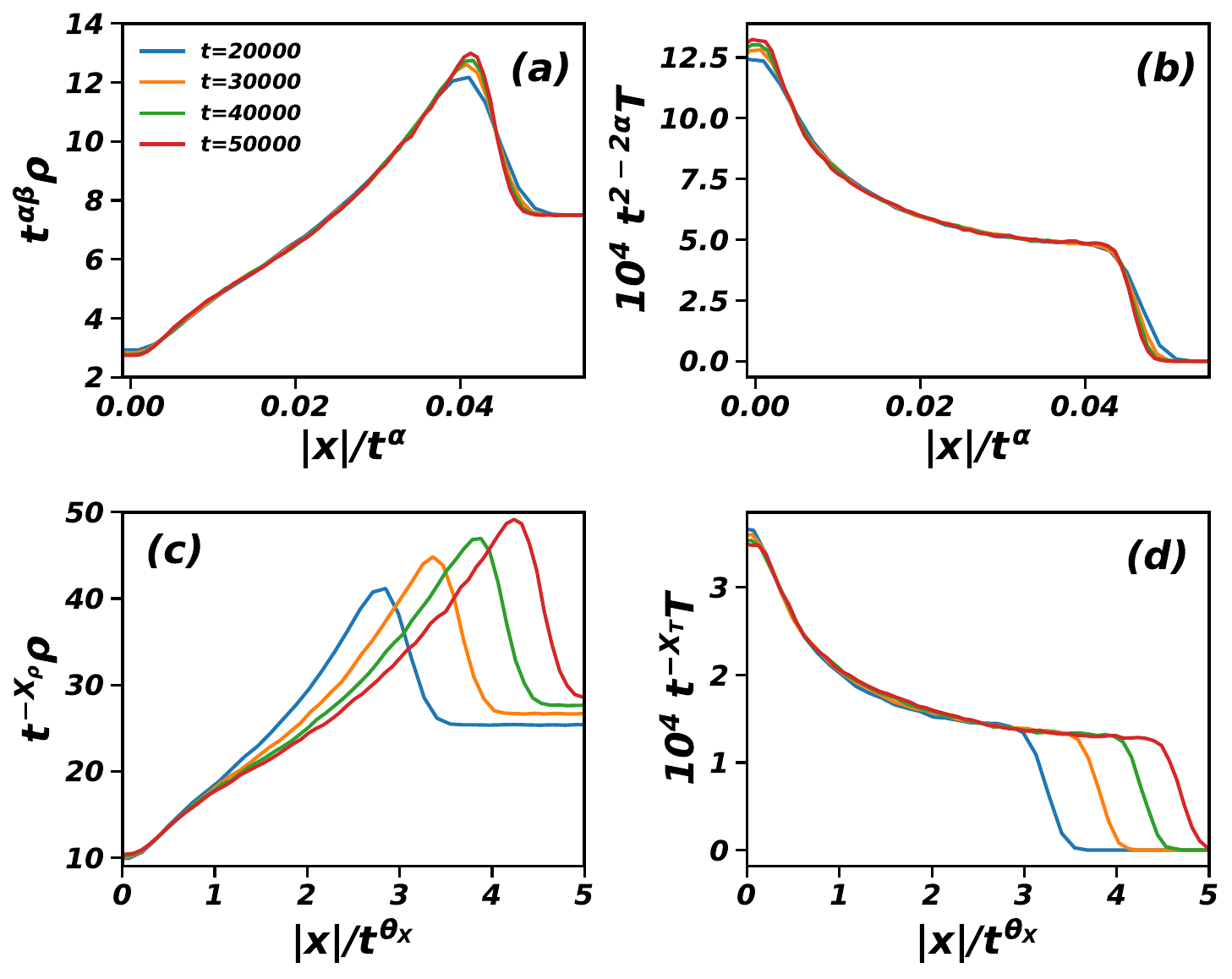}
\caption{Same as Fig.~\ref{core_scale_hxi1}, but for the nonuniform source
$f_D(\xi)=C_D\,\xi^{\beta-2}(1+4\xi^2)$ with $C_D=0.0844$
(Table~\ref{tab:CA_profiles}, $C_A=0.335$). Core exponents: $\theta_X=0.572$,
$X_\rho=-0.123$ and $X_T=0.123$.}
\label{core_scale_hxi1_4xi2}
\end{figure}

Close to the center, the data no longer collapse under the front scaling because of heat conduction. Instead they collapse when rescaled according to the core scaling laws~(\ref{coreRescR})--(\ref{coreRescT}). We demonstrate this with EDMD simulations in one dimension with $\delta=1$: for
Dokuchaev driving (Fig.~\ref{core_scale_expDok}) and for a driving with $C_A=0$
(Fig.~\ref{core_scale_exp0}), both at $\beta=0.5$, and for the two prescribed
sources $f_D=C_D\,\xi^{\beta-2}h(\xi)$ of Table~\ref{tab:CA_profiles} with
$h(\xi)=1$ (uniform heating, $C_A=3/4$ shown in Fig.~\ref{core_scale_hxi1}) and
$h(\xi)=1+4\xi^2$ ($C_A=0.335$ shown in Fig.~\ref{core_scale_hxi1_4xi2}), both at
$\beta=0$. In all cases the core and the front regions collapse separately under their
respective scalings, confirming the existence of two distinct scaling regimes
and the dependence of the core exponents on $C_A$. The two prescribed sources
heat the center at a finite rate but differ in their profiles. Their different
core exponents confirm that these are set by $C_A$ and not by the behavior of
the source at the center alone.

\section{\label{critical_drive} Critical driving}
Radial symmetry requires that, at the center, the gradients of temperature and
density vanish and the velocity is zero for all $t$. If the Euler solution violates
these conditions, heat conduction restores them in a core region, and the
scaling forms~(\ref{rescadist})--(\ref{defdotQ}) no longer hold there.
 
In all our EDMD and Navier--Stokes results, the rescaled temperature near the center behaves as $\widetilde{T}(\xi)\sim\xi^{-2}$ and $\widetilde{u}(\xi)\to$ const~\cite{joy2021shock3d,joy2021shock,kumar2024shock,kumar2025splashinhomogeneousgasdimension}, implying that the central temperature scales as $T(0,t)\sim \dot{R}(t)^2$ and velocity $u(0,t)=0$. Likewise, the rescaled density behaves as $\widetilde{R}(\xi)\sim\xi^{\beta}$~\cite{kumar2024shock,kumar2025splashinhomogeneousgasdimension}, implying $\rho(0,t)\sim R(t)^{-\beta}$. As discussed in Sec.~\ref{comparison_three_methods}, both follow from the flattening of the profiles by heat conduction. This density scaling is consistent with mass conservation: the mass in the disturbed region scales as $\mathcal{M} \sim R^{d-\beta}$ and its volume as $R^d$, so that the mean density scales as $R(t)^{-\beta}$. Since this holds for any profile, it is a consistency check rather than evidence for a flat core.
\begin{figure}
\includegraphics[width=\columnwidth]{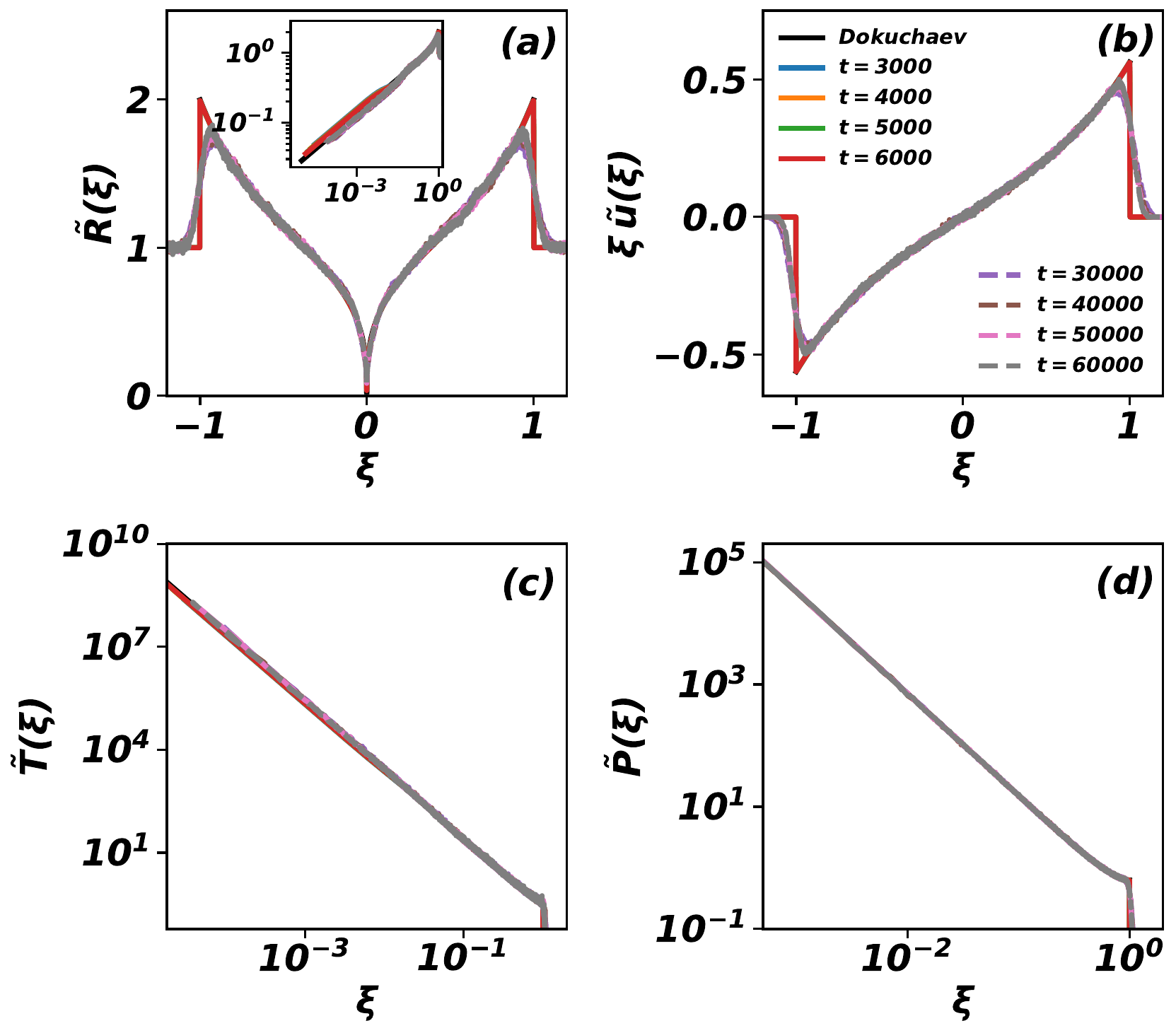}
\caption{Scaling functions for (a) density $\widetilde{R}$, (b) velocity $\widetilde{u}$, (c) temperature $\widetilde{T}$, and (d) pressure $\widetilde{P}$, from the Euler solution (solid black line), EDMD simulations (dashed lines) at $t=30000$, $40000$, $50000$, $60000$, and the Navier--Stokes equation (solid colored lines) at $t=3000$, $4000$, $5000$, $6000$, for Dokuchaev driving [Eq.~(\ref{F_Dok})] at the critical point $\beta=\beta_c=1/3$ with $\delta=1$ in one dimension.  The parameter values used in the Navier--Stokes equations to fit with EDMD data are $C_2=6$ and $C_3=25$. The three approaches agree over the entire range of $\xi$, confirming that the Euler equation captures the full shock structure for critical driving. Insets: the same data on logarithmic scales.}
\label{compare_scaledTQ_plot_critical_dok}
\end{figure}

If the Euler solution already possesses these exponents, $\theta_R=\beta$ and $\theta_T=2$, then it satisfies the physical boundary conditions at the center without help from heat conduction. Heat conduction is then subdominant everywhere, and the Euler equation describes the shock over the entire domain. We call such a driving critical. Setting $\theta_R=\beta$ in Eqs.~(\ref{asyArbMass})--(\ref{asyArbEne}) gives
\begin{align}
\theta_T &= 2,\\
u_0 &= \frac{\alpha\beta}{d},\\
C_A^{c} &= \alpha\beta + \frac{2(\alpha-1)}{\gamma-1},
\label{CAc}
\end{align}
where $C_A^c$ is the critical value of the central entropy production rate. Any driving with $f(\xi\to0)=C_A^c$ is critical. Equivalently, for given $C_A$, Eq.~(\ref{CAc}) determines a critical inhomogeneity exponent $\beta_c$. In one dimension with $\delta=1$, where $\alpha=3/(3-\beta)$ and $\gamma=3$, it reduces to $C_A=4\beta_c/(3-\beta_c)$, or
\begin{align}
\beta_c=\frac{3C_A}{4+C_A}, \quad \mathrm{for~} \delta=1,
\label{betac_1d}
\end{align}
which gives $\beta_c=0$, $1/3$, and $3/5$ for $C_A=0$, $1/2$, and $1$, respectively, as seen in Fig.~\ref{core_scale_exp}.

For Dokuchaev driving, $C_A=\delta/(\gamma-1)$ [Eq.~(\ref{asy_classDok})]. Equating this with Eq.~(\ref{CAc}) and using $\alpha=(2+\delta)/(2+d-\beta)$, the condition is met at
\begin{align}
\beta_c = \frac{d}{\gamma}, \label{crit_beta}
\end{align}
independently of $\delta$. One can check that at this value the Dokuchaev exponents~(\ref{asyR_arb}) and (\ref{asyT_arb}) indeed reduce to $\theta_R=\beta$ and $\theta_T=2$. Euler, Navier--Stokes, and EDMD solutions are therefore expected to coincide at $\beta=\beta_c$ for all $\delta$. Figure~\ref{compare_scaledTQ_plot_critical_dok} confirms this for $\beta_c=1/3$ in one dimension: all three approaches yield identical scaling functions over the full range of $\xi$.

For uniform heating in one dimension, $\alpha=1$ and $C_A=(3-2\beta)/4$ (Sec.~\ref{exactUniform}), while Eq.~(\ref{CAc}) gives $C_A^c=\beta$. The two coincide at $\beta=\delta=1/2$, where the uniform-heating solution, Eqs.~(\ref{UnifUtilde})--(\ref{exactU_1d}), has $\theta_R=\beta$ and $\theta_T=2$ and is therefore critical.

\section{\label{sec8-summary} Summary and discussion}

In summary, we studied the spatiotemporal evolution of density, velocity, and temperature for shocks driven by a continuous injection of energy, $E(t)\sim t^\delta$, into a gas at zero temperature with an initial density $\rho(r)=\rho_0 r^{-\beta}$. Combining exact solutions of the Euler equation, numerical integration of the Navier--Stokes equation, and EDMD simulations in one dimension, we showed that near the shock front the thermodynamic quantities are described by the Euler equation, while near the shock center heat conduction becomes relevant below a crossover length scale $X(t)$, leading to a core scaling distinct from the front scaling. We derived the core exponents for general driving and confirmed them in EDMD simulations for four different driving protocols.

The exact solutions provide two contrasting examples of driving. In Dokuchaev's solution, generalized here to inhomogeneous gases, the energy source is not specified in advance. We showed that it corresponds to a heating rate proportional to the local energy density, $\dot Q=\delta e/t$, so that the source adjusts to the flow. In contrast, the new exact solution for spatially uniform heating corresponds to a source that is prescribed independently of the flow, which is the more common situation in simulations and applications. This solution exists only along a line in the $(\beta,\delta)$ plane, given by Eq.~(\ref{deltaU}), and in one dimension it takes a simple closed form [Eqs.~(\ref{UnifUtilde})--(\ref{exactU_1d})]. For uniform heating, the amplitude $C_D$ is not a free parameter but is fixed by the global energy balance. We note that, for $\beta=\delta=1/2$ in one dimension, the uniform-heating solution has $\theta_R=\beta$ and $\theta_T=2$, and is therefore critical. It thus provides an example of an exact solution of the Euler equation that describes the shock over the entire disturbed region.

The core scaling for continuous driving is considerably richer than for an explosion. For an explosion, the core exponents are fixed once $\beta$ and $d$ are given. For continuous driving, there are infinitely many ways of distributing the injected energy in space, and one might expect the core exponents to depend on the details of the driving. Surprisingly, we find that the core exponents depend on the driving only through a single number, the rescaled entropy production rate $C_A$ at the shock center, equivalently the heating rate per unit pressure at the center, $t\dot Q/p$. Driving protocols with the same $C_A$ belong to the same universality class, and the explosion is recovered as the class $C_A=0$ at $\delta=0$. The critical value of $\beta$, at which heat conduction is subdominant everywhere, also depends on $C_A$. The asymptotic analysis also allows a branch with a cold core in ballistic expansion for $\alpha>1$, which, however, was not reached from the shock front in our numerical integrations of the Euler equation. Two points are worth emphasizing. First, for driving protocols whose heating rate vanishes at the center, $C_A=0$, independent of the driving. Second, for a prescribed source that heats the center at a finite rate, $C_A$ is not determined by the behavior of the source at the center alone, since it involves the central pressure, which is set by the solution as a whole. Sources with the same behavior at the center can therefore belong to different classes, as seen in Table~\ref{tab:CA_profiles} and in Figs.~\ref{core_scale_hxi1} and \ref{core_scale_hxi1_4xi2}. The core thus retains a memory of how the energy is injected, but only through $C_A$.

The universality classes are derived assuming that the scaling functions are power laws near the center. The absence of a mass current at the center rules out solutions in which the rescaled velocity diverges, and this, together with the energy equation, excludes power-law solutions when the heating rate diverges at the center, $f_D\sim\xi^{\theta}$ with $\theta<\beta-2$. For such driving protocols the Euler solution develops a hot and evacuated core in which the density vanishes faster than any power of $\xi$, and these driving protocols are not included in our classification.

Several directions remain open. All our simulations were performed in one dimension, where heat conduction is anomalous and the conductivity depends on density, $\lambda\propto\rho^{1/3}T^{1/2}$. It would be interesting to test the universality classes in two and three dimensions, where Fourier's law holds and the conductivity is independent of density [$b=0$ in Eq.~(\ref{eq5})], which changes the core exponents through Eq.~(\ref{pow_X}). In three dimensions and for $\beta>13/5$, the rescaled velocity and temperature of Dokuchaev's solution tend to constants at the center (branch (i-b)), and the corresponding core scaling remains to be determined. It would also be interesting to determine the core structure for driving protocols whose heating rate diverges at the center, where the Euler solution does not have a power-law form. In simulations of a prescribed source, $C_A$ can be measured directly as $t\dot Q/p$ at the center, which would provide an independent test of the classification. Finally, it would be interesting to extend the analysis to gases with internal degrees of freedom. We note that the core scaling discussed here does not have an analogue in granular gases. There, inelastic collisions lead to a dense shell that encloses an empty region, both for impulsive~\cite{pathak2012shock,boudet2009blast,barbier2015blast,barbier2016microscopic} and continuous driving~\cite{joy2017shock}, and there is no core to speak of.

\acknowledgments
All the simulations were carried out on the Clusters Contra and Tetris  at ICTS-TIFR Bengaluru. A.K. would like to acknowledge the support from the DAE, Government of India, under Project No. RTI4019.


%


\end{document}